\documentclass[preprint,12pt]{elsarticle}

\usepackage{amsmath,amssymb}
\usepackage{bm}

\usepackage{graphicx}
\usepackage{booktabs}

\usepackage{lineno}
\modulolinenumbers[5]

\usepackage{xcolor}
\usepackage{hyperref}

\hypersetup{
	colorlinks=true,
	citecolor=blue,
	linkcolor=black,
	urlcolor=blue
}

\biboptions{sort&compress}

\journal{Communications in Nonlinear Science and Numerical Simulation }

\begin{document}
	
	\begin{frontmatter}
		
		\title{Adaptive multiscale coupling framework based on discrete Boltzmann models}
		
		\author[address1]{Jianping Wang}
		
		\author[address2,address3]{Chuandong Lin\corref{mycorrespondingauthor1}}
		\cortext[mycorrespondingauthor1]{Corresponding author}
		\ead{linchd3@mail.sysu.edu.cn}
		
		\author[address1]{Demei Li}
		
		\author[address1]{Huilin Lai\corref{mycorrespondingauthor2}}
		\cortext[mycorrespondingauthor2]{Corresponding author}
		\ead{hllai@fjnu.edu.cn}
		
		\address[address1]{School of Mathematics and Statistics, Key Laboratory of Analytical Mathematics and Applications (Ministry of Education), Fujian Normal University, 350117 Fuzhou, China}
		
		\address[address2]{Sino-French Institute of Nuclear Engineering and Technology, Sun Yat-sen University, Zhuhai 519082, China}
		
		\address[address3]{State Key Laboratory of Explosion Science and Safety Protection, Beijing Institute of Technology, Beijing 100081, China.}
		
		\begin{abstract}
			Compressible flows frequently involve coupled physical processes across multiple spatiotemporal scales. To this end, an adaptive multiscale coupling framework is developed based on a multiple-relaxation-time central-moment discrete Boltzmann method. A two-dimensional 25-velocity model (D2V25) is constructed, satisfying the required 25 kinetic moment relations. Together with D2V25, the discrete Boltzmann method enables accurate simulations with tunable Prandtl numbers and specific-heat ratios, while providing direct access to thermodynamic non-equilibrium effects. Moreover, the adaptive multiscale coupling framework integrates the discrete velocity models, namely D2V9, D2V16, and D2V25, which correspond to the Euler-, Navier--Stokes-, and Burnett-levels, respectively. The framework supports prescribed temporal model transitions and spatially adaptive coupling based on the local Knudsen number. During model exchange, shared central moments are transferred directly, while the additional high-order moments required by the target model are reconstructed from the local equilibrium state. The updated central-moment vector is then transformed into the target velocity space using the inverse moment matrix associated with the target model. By combining high-order non-equilibrium resolution with computational efficiency, the adaptive multiscale framework provides a promising kinetic approach for engineering and scientific applications.
		\end{abstract}
		
	\end{frontmatter}
	
	\section{Introduction}
	
	Fluid motion in nature and engineering is often governed by coupled multiscale processes in both space and time. In aerospace applications, a vehicle may encounter continuum turbulence at low altitude, shock-wave propagation and boundary-layer interactions during high-speed flight~\cite{anderson2021modern,zhang2020research}, and rarefied non-equilibrium effects in near-space or re-entry environments~\cite{ivanov1998computational}. In subsurface systems, pore-scale displacement, interfacial transport, fracture-network flow, and reservoir-scale evolution are coupled through strong geometric heterogeneity~\cite{blunt2013pore,berre2019flow}. Similar multiscale features also arise in turbulent reacting flows for propulsion and energy conversion, as well as in shock-driven instabilities and mixing in inertial confinement fusion~\cite{zhou2025instabilities}. The essential difficulty in these problems lies not only in the wide range of characteristic scales, but also in the coexistence and dynamic evolution of different local flow regimes within the same physical system. For compressible gas flows, such regime coexistence is directly reflected in the local degree of rarefaction and thermodynamic non-equilibrium (TNE), which provides a physical basis for distinguishing the applicable modeling levels.
	
	The degree of rarefaction is commonly measured by the Knudsen number $\mathrm{Kn}$, defined as $\mathrm{Kn}=\lambda/L$, where $\lambda$ is the molecular mean free path and $L$ is a representative macroscopic length scale~\cite{shen2005rarefied,bird1994molecular}. Physically, $\mathrm{Kn}$ measures the extent to which the continuum assumption remains valid, or equivalently the degree to which molecular discreteness becomes important. According to its magnitude, gas flows are usually classified into the continuum regime $(\mathrm{Kn}<10^{-3})$, slip regime $(10^{-3}<\mathrm{Kn}<10^{-1})$, transition regime $(10^{-1}<\mathrm{Kn}<10)$, and free-molecular regime $(\mathrm{Kn}>10)$~\cite{tsien1946superaerodynamics,akhlaghi2023comprehensive}. The Euler and Navier--Stokes (NS) equations are mainly applicable in the continuum regime. In the slip regime, NS models can still be employed with appropriate boundary treatments, such as velocity slip and temperature jump conditions. However, within the Knudsen layer near solid boundaries, the velocity and temperature profiles cannot be accurately described by the conventional NS closure. As the flow enters the transition or free-molecular regime, high-order hydrodynamic models or kinetic descriptions become necessary.
	
	From the viewpoint of TNE, the same hierarchy can be characterized by the high-order kinetic moments of the deviation of the distribution function from equilibrium~\cite{gan2022discrete}. The Euler-level corresponds to local equilibrium, the NS-level describes weak non-equilibrium through first-order dissipative effects, and the Burnett-level accounts for higher-order non-equilibrium contributions~\cite{guo2025thermodynamic}. In practical multiscale flows, both $\mathrm{Kn}$ and the TNE intensity may vary significantly in space and time. A continuum model may miss essential non-equilibrium information near shocks, interfaces, walls, and steep thermal gradients, whereas a uniformly high-order kinetic model is often computationally expensive when strong non-equilibrium is localized. Therefore, the key issue is to construct a stable coupling strategy that activates different kinetic levels according to the local physical state~\cite{e2007heterogeneous}.
	
	The lattice Boltzmann method (LBM) has emerged as a powerful mesoscopic numerical tool for modeling complex fluid flows~\cite{wang2026heuristic}, benefiting from its local computation pattern, excellent parallelizability, and inherent capability to capture interfacial and multiphysical flow behaviors~\cite{guo2013lattice}. Recent advances have substantially extended the applicability of LBM to sophisticated engineering scenarios, including multicomponent multiphase flows~\cite{qiao2024ate}, reactive interfacial transport~\cite{chen2026diffuse}, high-density-ratio two-phase dynamics~\cite{liang2018phase}, surfactant-laden wall-bounded flows~\cite{liang2026lattice}, and cryogenic multiphase processes~\cite{HernandezPerez2026CCC}. Theoretical improvements have also been made to suppress spurious pressure oscillations and enhance the numerical robustness of turbulence simulations~\cite{qi2025analysis}. Meanwhile, multiple-relaxation-time and phase-field-based LBM schemes have been continuously optimized to reduce spurious velocities and enhance interface-capturing accuracy~\cite{liang2014phase}. Despite these advances, conventional LBM models generally employ fixed discrete velocity stencils and are primarily designed for continuum-scale incompressible or weakly compressible flows. Such fixed-stencil configurations lack flexible kinetic-level customization, making them incapable of systematically describing variable-order TNE effects spanning continuum to rarefied flow regimes. This fundamental limitation restricts the capability of conventional LBM for simulating cross-regime flows with spatially varying TNE effects.
	
	Various multiscale coupling methods have been developed for this purpose, including adaptive continuum--direct simulation Monte Carlo (DSMC) methods~\cite{garcia1999adaptive,li2014coupled}, hybrid LBM/molecular dynamics schemes~\cite{sega2013mesoscale}, adaptive velocity-stencil LBMs~\cite{coreixas2020adaptive}, grid-refined LBM~\cite{stiebler2008advection}, multiscale semi-Lagrangian LBM and discrete velocity methods~\cite{kallikounis2021multiscale,yuan2021novel}, and unified gas-kinetic schemes~\cite{guo2021progress}. These studies demonstrate that substantial efficiency can be achieved when the numerical description follows the local flow regime. Nevertheless, coupling models with different state variables, velocity spaces, and closure assumptions remains challenging. Interface exchange may introduce interpolation errors, conservation defects, and ambiguity in reconstructing missing high-order information. These difficulties are particularly prominent in compressible non-equilibrium flows, where the high-order kinetic structure controls stress, heat flux, and other TNE effects.
	
	The discrete Boltzmann method (DBM) provides a natural kinetic basis for addressing this problem~\cite{huang2025ate}. In the DBM, the discrete velocity model is designed to satisfy the kinetic moment relations required at the target hydrodynamic level. This construction allows Euler-, NS-, and Burnett-level descriptions to be formulated within a unified mesoscopic framework and identified through Chapman--Enskog (CE) analysis~\cite{xu2024advances}. Moreover, the kinetic moments of the non-equilibrium distribution function provide direct access to both hydrodynamic and TNE effects~\cite{gan2022discrete}. This capability has been demonstrated in studies of compressible Rayleigh--Taylor (RT) instability, where the evolution of interface morphology and non-equilibrium effects can be analyzed simultaneously~\cite{lai2025kinetic}. Recent DBM investigations have further examined the influence of relaxation time on Kelvin--Helmholtz instability~\cite{lai2026kh} and the effect of reflection distance on Richtmyer--Meshkov instability during reshock~\cite{lai2026rm}. These applications demonstrate the ability of DBM to resolve complex compressible flows involving shocks, interfaces, and strong gradients~\cite{guo2025thermodynamic}. Its local information-exchange formulation also facilitates efficient parallelization for large-scale computations.
	
	For high-order non-equilibrium modeling, the central-moment discrete Boltzmann method (CDBM) offers further advantages. By performing relaxation in central-moment space, the CDBM describes kinetic modes relative to the local flow velocity and provides a more direct representation of thermal fluctuations and non-equilibrium transport. Recent studies have shown that the CDBM can recover the target macroscopic equations without auxiliary correction terms~\cite{su2025central,wu2025burnett} and can characterize TNE effects in compressible and reactive flows with improved moment consistency~\cite{chen2025burnett}. Nevertheless, existing DBM and CDBM implementations adopt a single fixed discrete velocity model across the entire computational domain and throughout simulation time. While such single-model configurations yield accurate results for globally non-equilibrium problems, they incur prohibitive computational overhead when strong thermodynamic non-equilibrium occurs only in localized regions. Consequently, the intrinsic multiscale potential of kinetic-based DBM/CDBM approaches remains under-utilized for practical compressible flow simulations.
	
	Motivated by these considerations, the present work develops the first multiscale coupling CDBM framework for compressible flows, with external force under consideration. The framework unifies the discrete velocity models D2V9, D2V16, and D2V25, corresponding to the Euler-, NS-, and Burnett-levels, respectively. The three discrete velocity sets are coupled adaptively in space and time according to the local $\mathrm{Kn}$ or TNE intensity. Information exchange between the discrete velocity models is performed in central-moment space: the moments shared by low-order levels are transferred directly, while the additional high-order moments required by a finer model are reconstructed from the local equilibrium state. In this way, the proposed framework enables consistent information transfer among different kinetic resolutions without empirical interpolation between incompatible velocity sets. Therefore, the framework provides an adaptive and physically interpretable route for simulating compressible multiscale flows in which strong non-equilibrium appears locally or transiently.
	
	The main contributions of this work are threefold. First, an adaptive spatiotemporal coupling strategy is proposed to integrate Euler-, NS-, and Burnett-level CDBM models into a unified multiscale framework, so that high-order kinetic resolution is used only where strong non-equilibrium requires it. Second, a redesigned circular D2V25 velocity model is constructed to improve the angular isotropy of high-order central moments and reduce directional errors near steep gradients. Third, a central-moment external-force scheme is incorporated into the adaptive hierarchy, enabling force-driven compressible multiscale simulations while preserving the moment consistency required for Burnett-level modeling.
	
	The remainder of this paper is organized as follows. Section~\ref{II} presents the DBM and the adaptive spatiotemporal coupling strategy. Section~\ref{III} validates the method through five benchmarks: Couette flow, the Sod shock tube, free falling, shock-wave propagation, and RT instability. Section~\ref{IV} summarizes the conclusions.
	
	\section{Discrete Boltzmann method} \label{II}
	
	In this section, we present a coupled multiscale framework of CDBMs for two-dimensional compressible flows with external forcing. The framework consistently connects the Euler-, NS-, and Burnett-levels through the D2V9, D2V16, and D2V25 models, respectively. A central-moment force coupling scheme and an adaptive spatiotemporal coupling strategy are further incorporated to improve accuracy and efficiency in capturing hydrodynamic and TNE effects.
	
	\subsection{Discrete Boltzmann equation}
	
	The evolution of a compressible fluid under an external force is described, at the kinetic level, by the discrete Boltzmann equation formulated in central moment space. The governing equation reads
	\begin{equation}\label{DBM}
		\frac{\partial \textbf{f}}{\partial t} + \textbf{v} \cdot \nabla \textbf{f} = \bm{\Omega} + \textbf{F}
		\text{,}
	\end{equation}
	where \(t\) denotes time and \(\nabla\) the spatial gradient operator. The column vector \(\mathbf{f} = (f_1, f_2, \ldots, f_N)^{\mathrm{T}}\) assembles the discrete distribution functions \(f_i\) associated with each discrete velocity \(\mathbf{v}_i\), where \(N\) is the total number of discrete velocities. The diagonal matrix \(\mathbf{v} = \operatorname{diag}(\mathbf{v}_1, \mathbf{v}_2, \ldots, \mathbf{v}_N)\) contains the discrete velocities. On the right-hand side, \(\bm{\Omega}\) stands for the collision operator and \(\mathbf{F} = (F_1, F_2, \ldots, F_N)^{\mathrm{T}}\) represents the discrete force distribution. The superscript \(\mathrm{T}\) denotes matrix transposition.
	
	From the discrete distribution function $f_i$, the density $\rho$, flow velocity $\textbf{u}$, and total energy $E$ are obtained as
	\begin{equation}
		\rho = \sum_{i} f_i
		\text{,}
	\end{equation}
	\begin{equation}
		\rho \textbf{u} = \sum_{i} f_i \textbf{v}_i
		\text{,}
	\end{equation}
	\begin{equation}
		E = \frac{1}{2} \sum_{i} f_i \left(|\textbf{v}_i|^2 + \eta_i^2\right)
		\text{,}
	\end{equation}
	from which the temperature $T$ is determined by the equipartition relation
	\begin{equation}
		T = \frac{2E - \rho |\textbf{u}|^2}{\rho \left(D + I\right)}
		\text{,}
	\end{equation}
	with $D=2$ denoting the spatial dimensionality and $I$ the number of extra internal degrees of freedom accounting for vibrational and rotational molecular motion. The parameter $\eta_i$, attached to the $i$-th discrete velocity, is used to describe the internal energies associated with the extra degrees of freedom. As the discrete distribution function evolves according to Eq.~(\ref{DBM}), the macroscopic observables evolve simultaneously. 
	
	\subsection{Collision operator and moment constraints}
	\label{sec:collision}
	
	The collision term describes the relaxation of the distribution
	function toward local equilibrium in central-moment space:
	\begin{equation}\label{CollisionTerm}
		\bm{\Omega}
		=-\mathbf{C}^{-1}\mathbf{S}
		\left(\bar{\mathbf f}-\bar{\mathbf f}^{\mathrm{eq}}\right)
		\text{.}
	\end{equation}
	Here $\mathbf S=\operatorname{diag}(S_1,S_2,\ldots,S_{N})$ denotes the diagonal matrix of the relaxation frequencies that control the ${N}$ central moments approaching the equilibrium state. $\mathbf{C}^{-1}$ is the inverse matrix of $\mathbf{C}$ which transforms between velocity space and central-moment space. The two column vectors \(\bar{\mathbf f} = (\bar{f}_1, \bar{f}_2, \ldots, \bar{f}_N)^{\mathrm T}\) and \(\bar{\mathbf f}^{\mathrm{eq}} = (\bar{f}_1^{\mathrm{eq}}, \bar{f}_2^{\mathrm{eq}}, \ldots, \bar{f}_{N}^{\mathrm{eq}})^{\mathrm T}\) represent the central moments of the discrete distribution function and the discrete equilibrium distribution function, respectively.
	
	To recover the hydrodynamic equations, the velocity stencil should reproduce the required moment hierarchy of the equilibrium distribution function. For this sake, the Maxwell--Boltzmann distribution function is introduced below
	\begin{equation}\label{feq}
		f^{\mathrm{eq}}
		=n\left(\frac{m}{2\pi T}\right)^{D/2}
		\left(\frac{m}{2\pi I T}\right)^{1/2}
		\exp\left(-\frac{m|\mathbf v-\mathbf u|^2}{2T}
		-\frac{m\eta^2}{2IT}\right)
		\text{,}
	\end{equation}
	where $n$ is the particle number density, $m=1$ is the particle mass,
	and $\eta$ is the continuous internal-energy coordinate associated with
	the extra degrees of freedom $I$. Then, the moment constraints are written as
	\begin{align}
		&\sum_i f_i^{\mathrm{eq}}\Psi_i
		= \iint f^{\mathrm{eq}}\Psi\,\mathrm d\mathbf v\,\mathrm d\eta,
		\label{feq_M}
	\end{align}
	where $\mathbf v^*=\mathbf v-\mathbf u$ and $\mathbf v_i^*=\mathbf v_i-\mathbf u$ are the continuous and discrete peculiar velocities, respectively. The moment kernels $\Psi$ and their discrete counterparts $\Psi_i$ are imposed hierarchically according to the target hydrodynamic level. For the Euler-level, the required continuous kernels are $1$, $\mathbf v^*$, $|\mathbf v^*|^2+\eta^2$, $\mathbf v^*\mathbf v^*$, and $(|\mathbf v^*|^2+\eta^2)\mathbf v^*$,  with the corresponding discrete kernels $1$, $\mathbf v_i^*$, $|\mathbf v_i^*|^2+\eta_i^2$, $\mathbf v_i^*\mathbf v_i^*$, and $(|\mathbf v_i^*|^2+\eta_i^2)\mathbf v_i^*$,. These four groups enforce mass, momentum, and energy conservation and determine the equilibrium momentum flux, and are therefore sufficient for the D2V9 model. For the NS-level, three additional continuous kernels, $\mathbf v^*\mathbf v^*\mathbf v^*$, and $(|\mathbf v^*|^2+\eta^2)\mathbf v^*\mathbf v^*$, together with their discrete counterparts $\mathbf v_i^*\mathbf v_i^*\mathbf v_i^*$, and $(|\mathbf v_i^*|^2+\eta_i^2)\mathbf v_i^*\mathbf v_i^*$, are included to resolve the first-order non-equilibrium fluxes in the D2V16 model. For the Burnett-level, the kernel set is further extended by $\mathbf v^*\mathbf v^*\mathbf v^*\mathbf v^*$ and $(|\mathbf v^*|^2+\eta^2)\mathbf v^*\mathbf v^*\mathbf v^*$, along with their discrete counterparts $\mathbf v_i^*\mathbf v_i^*\mathbf v_i^*\mathbf v_i^*$ and $(|\mathbf v_i^*|^2+\eta_i^2)\mathbf v_i^*\mathbf v_i^*\mathbf v_i^*$. These final constraints complete the high-order moment hierarchy required for Burnett-level hydrodynamics and TNE diagnostics in the D2V25 model.

	Substituting the continuous equilibrium distribution in Eq.~\eqref{feq} into the moment constraints in Eq.~\eqref{feq_M} yields the corresponding equilibrium moments. These constraints can be expressed in matrix form as
	\begin{equation}
		\bar{\mathbf f}^{\mathrm{eq}}
		=\mathbf C\cdot\mathbf f^{\mathrm{eq}},
		\label{barfeq}
	\end{equation}
	where $\mathbf f^{\mathrm{eq}}=
	(f_1^{\mathrm{eq}},f_2^{\mathrm{eq}},\ldots,f_N^{\mathrm{eq}})^{\mathrm T}$
	denotes the discrete equilibrium distribution vector, and
	$\bar{\mathbf f}^{\mathrm{eq}}$ is the corresponding equilibrium moment vector. The matrix $\mathbf C$ is constructed from the independent components of the discrete central-moment kernels. The equilibrium moments are determined by the macroscopic variables $\rho$, $\mathbf u$, and $T$, and their explicit expressions are provided in ~\ref{APPENDIXA}.
	
	The discrete velocity and internal-energy parameters are selected to ensure that $\mathbf C$ is nonsingular. The discrete equilibrium distribution functions can then be obtained through inverse moment transformation:
	\begin{equation}
		\mathbf f^{\mathrm{eq}}
		=\mathbf C^{-1}\cdot\bar{\mathbf f}^{\mathrm{eq}}.
		\label{feq_inversion}
	\end{equation}
	
	Similarly, the transformation between the discrete distribution functions and their central moments is written as
	\begin{equation}
		\bar{\mathbf f}=\mathbf C\cdot\mathbf f,
		\label{cfeq}
	\end{equation}
	where $\mathbf f$ and $\bar{\mathbf f}$ denote the discrete distribution vector and its central-moment representation, respectively.

	\subsection{Force term}
	\label{sec:force_coupling}
	
	The force term takes the following form~\cite{Lin2017PRE},
	\begin{equation}
		F = -\textbf{\textit{a}} \cdot \frac{\partial f}{\partial \mathbf{v}} \approx -\textbf{\textit{a}}\cdot \frac{\partial f^{\mathrm{eq}}}{\partial \mathbf{v}} = -\frac{m\,\textbf{\textit{a}} \cdot (\mathbf{v} - \mathbf{u})}{T}\, f^{\mathrm{eq}},
		\label{Expression_force_term}
	\end{equation}
	where \(\boldsymbol{a} = \sum_{\alpha} a_{\alpha} \mathbf{e}_{\alpha}\) represents the body acceleration and \(\mathbf{e}_{\alpha}\) is the unit vector in the \(\alpha\) direction. This linearized approximation is valid for small departures from equilibrium and is commonly employed in kinetic models with external forces.
	
	Accordingly, the discrete force term $F_i$ is required to satisfy the same central-moment projections as the equilibrium distribution,
	\begin{equation}
		\sum_i F_i \Psi_i = \iint F\Psi \,\mathrm{d}\mathbf{v}\,\mathrm{d}\eta
		\text{,}
		\label{F_M}
	\end{equation}
	where $\Psi$ and $\Psi_i$ are defined in Eq.~(\ref{feq_M}). Substituting Eq.~(\ref{Expression_force_term}) into Eq.~(\ref{F_M}), we obtain,
	\begin{equation}
		\bar{\mathbf{F}} = \mathbf{C}\cdot\mathbf{F}
		\text{,}
		\label{Matrix_form_force}
	\end{equation}
	and hence
	\begin{equation}
		\mathbf{F} = \mathbf{C}^{-1}\cdot\bar{\mathbf{F}}
		\text{.}
		\label{Expression_force_i}
	\end{equation}
	Here, $\mathbf{F}=(F_1,\ldots,F_N)^{\mathrm T}$ and $\bar{\mathbf{F}}=(\bar{F}_1,\ldots,\bar{F}_N)^{\mathrm T}$ denote the force vectors in velocity space and central-moment space, respectively. For D2V9 $(N=9)$, the non-zero components are $\bar{F}_2=\rho a_x$, $\bar{F}_3=\rho a_y$, $\bar{F}_8=\rho a_x(D+I+2)T$, and $\bar{F}_9=\rho a_y(D+I+2)T$, while $\bar{F}_1=\bar{F}_4=\bar{F}_5=\bar{F}_6=\bar{F}_7=0$. For D2V16 $(N=16)$, the first nine components retain the values of D2V9, and four additional non-zero components are introduced: $\bar{F}_{10}=3\rho a_xT$, $\bar{F}_{11}=\rho a_yT$, $\bar{F}_{12}=\rho a_xT$, and $\bar{F}_{13}=3\rho a_yT$. The remaining components satisfy $\bar{F}_{14}=\bar{F}_{15}=\bar{F}_{16}=0$. For D2V25 $(N=25)$, the components inherited from D2V16 remain unchanged. Among the newly introduced higher-order components, the non-zero terms are $\bar{F}_{22}=3\rho a_xT^2(D+I+4)$, $\bar{F}_{23}=\rho a_yT^2(D+I+4)$, $\bar{F}_{24}=\rho a_xT^2(D+I+4)$, and $\bar{F}_{25}=3\rho a_yT^2(D+I+4)$, whereas $\bar{F}_{17}=\bar{F}_{18}=\bar{F}_{19}=\bar{F}_{20}=\bar{F}_{21}=0$.
	
	\subsection{Discrete velocity models}
	\label{sec:DVM}
	
\begin{figure}
		\begin{center}
			\includegraphics[width=0.88\textwidth]{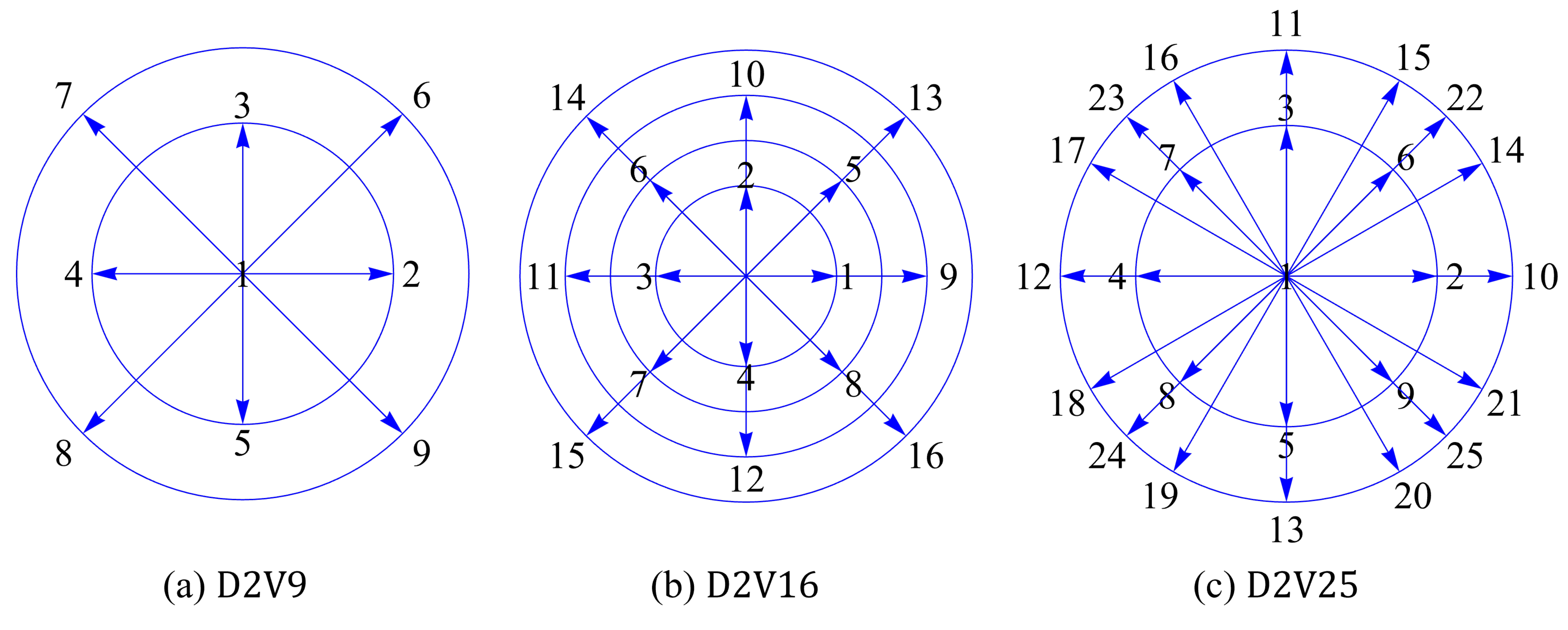}
		\end{center}
		\caption{Sketch of the discrete velocities: (a) D2V9, (b) D2V16, and (c) D2V25}
		\label{Fig01}
	\end{figure}

	The adaptive spatiotemporal coupling strategy employs three discrete
	velocity models, namely D2V9, D2V16, and D2V25, as shown in Fig.~\ref{Fig01}.
	These models are introduced as a hierarchy of kinetic resolutions to match the local degree of non-equilibrium. When the flow remains close to thermodynamic equilibrium, the Euler-level model D2V9 is used to minimize the computational cost. For weak departures from equilibrium, the NS-level model D2V16 is adopted to resolve the first-order non-equilibrium fluxes and thereby capture the weakly non-equilibrium evolution more accurately. In regions of significant non-equilibrium, the Burnett-level model D2V25 is required to resolve the higher-order non-equilibrium physics~\cite{wu2025burnett}.
	
	Firstly, the D2V9 model is the most compact member of the hierarchy~\cite{lin2023discrete}. It contains
	one rest velocity and two circular speed layers, with four axial
	directions and four diagonal directions. It is mainly used in regions
	where the flow remains close to local thermodynamic equilibrium. The discrete
	velocities are written as
	\begin{equation}
		\mathbf{v}_i =
		\begin{cases}
			(0,0), & i=1, \\[2pt]
			{\rm cyc}: v_a(\pm 1,0), & 2\leq i\leq 5, \\[2pt]
			v_b\left(\pm\dfrac{\sqrt{2}}{2},\pm\dfrac{\sqrt{2}}{2}\right),
			& 6\leq i\leq 9,
		\end{cases}
		\label{v_D2V9}
	\end{equation}
	where ${\rm cyc}$ denotes cyclic permutation of the coordinate
	components. The corresponding internal-energy parameters are
	\begin{equation}
		\eta_i =
		\begin{cases}
			\eta_a, & i=1, \\
			\eta_b, & 2\leq i\leq 5, \\
			\eta_c, & 6\leq i\leq 9.
		\end{cases}
		\label{eta_D2V9}
	\end{equation}
	
	Furthermore, the D2V16 model provides a higher kinetic resolution by adding two more speed layers~\cite{su2025central}. This larger set supplies additional independent moment constraints and is suited to regions where the NS-level non-equilibrium fluxes become more pronounced. Its velocity set is
	\begin{equation}
		\mathbf{v}_i =
		\begin{cases}
			{\rm cyc}: v_a(\pm 1,0), & 1\leq i\leq 4, \\[2pt]
			v_b\left(\pm\dfrac{\sqrt{2}}{2},\pm\dfrac{\sqrt{2}}{2}\right),
			& 5\leq i\leq 8, \\[2pt]
			{\rm cyc}: v_c(\pm 1,0), & 9\leq i\leq 12, \\[2pt]
			v_d\left(\pm\dfrac{\sqrt{2}}{2},\pm\dfrac{\sqrt{2}}{2}\right),
			& 13\leq i\leq 16,
		\end{cases}
		\label{v_D2V16}
	\end{equation}
	with
	\begin{equation}
		\eta_i =
		\begin{cases}
			\eta_a, & 1\leq i\leq 4, \\
			\eta_b, & 5\leq i\leq 8, \\
			\eta_c, & 9\leq i\leq 12, \\
			\eta_d, & 13\leq i\leq 16.
		\end{cases}
		\label{eta_D2V16}
	\end{equation}
	
	Finally, let us design a new discrete velocity model D2V25. It consists of one rest velocity, an inner circular layer with eight directions, and an outer circular layer with sixteen directions. This configuration is particularly well suited to strongly non-equilibrium regions such as shock fronts, sharp interfaces, and other high-gradient structures, where Burnett-level central moments must be resolved accurately. 
	
	The discrete velocities are defined as
	\begin{equation}
		\mathbf{v}_i =
		\begin{cases}
			(0,0), & i=1, \\
			{\rm cyc}: v_a(\pm 1,0), & 2\leq i\leq 5, \\[2pt]
			v_a\left(\pm\dfrac{\sqrt{2}}{2},\pm\dfrac{\sqrt{2}}{2}\right),
			& 6\leq i\leq 9, \\[2pt]
			{\rm cyc}: v_b(\pm 1,0), & 10\leq i\leq 13, \\[2pt]
			{\rm cyc}: v_b\left(\pm\dfrac{\sqrt{3}}{2},\pm\dfrac{1}{2}\right),
			& 14\leq i\leq 21, \\[10pt]
			v_b\left(\pm\dfrac{\sqrt{2}}{2},\pm\dfrac{\sqrt{2}}{2}\right),
			& 22\leq i\leq 25.
		\end{cases}
		\label{v_D2V25}
	\end{equation}
	Meanwhile, the auxiliary internal-energy parameter is assigned as
	\begin{equation}
		\eta_i =
		\begin{cases}
			0, & i=1, \\
			\eta_a, & 2\leq i\leq 5 \;\; \text{and} \;\; 14\leq i\leq 21, \\
			\eta_b, & 6\leq i\leq 9 \;\; \text{and} \;\; 22\leq i\leq 25, \\
			\eta_c, & 10\leq i\leq 13.
		\end{cases}
		\label{eta_D2V25}
	\end{equation}
	
	Across the above three velocity models, the speed parameters $v_a$, $v_b$, $v_c$, and $v_d$, together with the internal-energy parameters $\eta_a$, $\eta_b$, $\eta_c$, and $\eta_d$, are adjustable. On the one hand, the discrete speeds should be chosen with reference to the local sound speed $c_s=\sqrt{\gamma T/m}$ and the typical flow velocity $|\mathbf{u}|$, where $\gamma=(D+I+2)/(D+I)$ is the specific heat ratio. In practice, the velocity shells are arranged so that the largest discrete speed is larger than the average particle speed in the simulation. On the other hand, at equilibrium, the internal energies obey the equipartition relation
	$\frac{1}{2}m\bar{\eta}^2=\frac{1}{2}IT$, where $\bar{\eta}^2$ denotes
	the average of $\eta^2$. Therefore, the values of $\eta_i$ should be set around $\bar{\eta}$. 
	
	It is noteworthy that the three models form a compact and ordered velocity hierarchy. D2V9 offers the lowest computational cost, D2V16 strengthens the description of first-order non-equilibrium fluxes, and D2V25 provides the highest physical accuracy required for Burnett-level kinetic effects. The adaptive algorithm can therefore allocate kinetic resolution where it is physically required, thereby simultaneously preserving physical accuracy and computational efficiency.
	
	\subsection{Hydrodynamic equations with non-equilibrium quantities}
	\label{Sec:hydro_noneq}
	
	By applying the CE expansion to the CDBM, the corresponding
	hydrodynamic equations can be recovered in the continuum limit~\cite{su2025central,wu2025burnett}.
	The Euler, NS, and Burnett descriptions are presented in a unified form, where $q$ specifies the hydrodynamic level. The macroscopic
	equations are written as
	\begin{equation}
		\frac{\partial \rho}{\partial t}
		+\frac{\partial(\rho u_\alpha)}{\partial r_\alpha}=0
		\text{,}
		\label{Hydro_mass_unified}
	\end{equation}
	\begin{equation}
		\frac{\partial(\rho u_\alpha)}{\partial t}
		+\frac{\partial}{\partial r_\beta}
		\left(
		p\delta_{\alpha\beta}
		+\rho u_\alpha u_\beta
		+\Delta_{2,\alpha\beta}^{*}
		\right)
		=\rho a_\alpha
		\text{,}
		\label{Hydro_momentum_unified}
	\end{equation}
	\begin{equation}
		\frac{\partial E}{\partial t}
		+\frac{\partial}{\partial r_\alpha}
		\left[
		(E+p)u_\alpha
		+u_\beta\Delta_{2,\alpha\beta}^{*}
		+\Delta_{3,1,\alpha}^{*}
		\right]
		=\rho a_\alpha u_\alpha
		\text{.}
		\label{Hydro_energy_unified}
	\end{equation}
	Here, $p=\rho T$ is the pressure, $E=e+\rho u_\alpha u_\alpha/2$ is the total
	energy, and $e=(D+I)\rho T/2$ is the internal energy. The acceleration
	$a_\alpha$ is induced by the external force per unit mass, $\delta_{\alpha\beta}$
	is the Kronecker delta, and repeated Greek indices imply summation over the
	two spatial directions $x$ and $y$.
	
	The non-equilibrium fluxes retained at level $q$ are defined as
	\begin{equation}
		\Delta_{2,\alpha\beta}^{*}
		=\sum_{s=0}^{q}\Delta_{2,\alpha\beta}^{*(s)}
		\text{,}
		\label{Delta2_q_definition}
	\end{equation}
	\begin{equation}
		\Delta_{3,1,\alpha}^{*}
		=\sum_{s=0}^{q}\Delta_{3,1,\alpha}^{*(s)}
		\text{,}
		\label{Delta31_q_definition}
	\end{equation}
	with $\Delta_{2,\alpha\beta}^{*,(0)}=0$ and
	$\Delta_{3,1,\alpha}^{*,(0)}=0$. Therefore, the cases $q=0$, $q=1$, and $q=2$ correspond to the Euler-, NS-, and Burnett-level equations, respectively. In the adaptive hierarchy adopted in this work, these three levels are realized by the D2V9, D2V16, and D2V25 discrete velocity models, respectively, as summarized in Table~\ref{tab:DVM_hydro_hierarchy}.
	
	\begin{table}[htbp]
		\centering
		\caption{DVM hierarchy and retained non-equilibrium quantities}
		\label{tab:DVM_hydro_hierarchy}
		\begin{tabular}{c l c l}
			\toprule
			$q$ & DVM & Hydrodynamic level & Non-equilibrium quantities \\
			\midrule
			0 & D2V9  & Euler   & 0 \\
			1 & D2V16 & NS      & $\Delta_{2,\alpha\beta}^{(1)},\quad \Delta_{3,1,\alpha}^{(1)}$ \\
			2 & D2V25 & Burnett & $\Delta_{2,\alpha\beta}^{(1)}+\Delta_{2,\alpha\beta}^{(2)},\quad
			\Delta_{3,1,\alpha}^{(1)}+\Delta_{3,1,\alpha}^{(2)}$ \\
			\bottomrule
		\end{tabular}
	\end{table}
	
	Thus, D2V9 carries the equilibrium hydrodynamic
	description, D2V16 further resolves the first-order
	non-equilibrium stress and heat-flux contributions, and D2V25
	includes the second-order Burnett corrections required in strongly
	non-equilibrium regions. 
	
	At the NS-level, the first-order non-equilibrium quantities appearing in
	Eqs.~(\ref{Hydro_momentum_unified}) and~(\ref{Hydro_energy_unified}) are
	\begin{equation}
		\Delta_{2,\alpha\beta}^{*(1)}
		=\frac{\rho T}{S_{\alpha\beta}}
		\left(
		\frac{2\delta_{\alpha\beta}}{D+I}
		\frac{\partial u_\chi}{\partial r_\chi}
		-\frac{\partial u_\alpha}{\partial r_\beta}
		-\frac{\partial u_\beta}{\partial r_\alpha}
		\right)
		\text{,}
		\label{Delta2_first_order_rewritten}
	\end{equation}
	\begin{equation}
		\Delta_{3,1,\alpha}^{*(1)}
		=-\kappa_\alpha
		\frac{\partial T}{\partial r_\alpha}
		\text{,}
		\label{Delta31_first_order_rewritten}
	\end{equation}
	where $\kappa_x=(D+I+2)\rho T/(2S_8)$ and
	$\kappa_y=(D+I+2)\rho T/(2S_9)$. For the two-dimensional ordering adopted
	here, $S_{xx}=S_5$, $S_{xy}=S_6$, and $S_{yy}=S_7$. If
	$S_5=S_6=S_7=S_\mu$ and $S_8=S_9=S_\kappa$, the transport coefficients reduce
	to $\mu=\rho T/S_\mu$, $\nu=T/S_\mu$,
	$\mu_B=\mu[2/D-2/(D+I)]$, and
	$\kappa=(D+I+2)\rho T/(2S_\kappa)$. Here, $\mu$, $\nu$, $\mu_B$, and $\kappa$
	denote the dynamic viscosity, kinematic viscosity, bulk viscosity, and thermal
	conductivity, respectively.
	
	At the Burnett-level, the second-order non-equilibrium contributions are
	retained in addition to the first-order ones. The connection between the
	CE-order contributions and the central-moment components is
	$\Delta_{2,xx}^{*(1)}=\bar f_5^{(1)}$,
	$\Delta_{2,xy}^{*(1)}=\Delta_{2,yx}^{*(1)}=\bar f_6^{(1)}$,
	$\Delta_{2,yy}^{*(1)}=\bar f_7^{(1)}$,
	$\Delta_{3,1,x}^{*(1)}=\bar f_8^{(1)}/2$, and
	$\Delta_{3,1,y}^{*(1)}=\bar f_9^{(1)}/2$ for the first-order terms, and
	$\Delta_{2,xx}^{*(2)}=\bar f_5^{(2)}$,
	$\Delta_{2,xy}^{*(2)}=\Delta_{2,yx}^{*(2)}=\bar f_6^{(2)}$,
	$\Delta_{2,yy}^{*(2)}=\bar f_7^{(2)}$,
	$\Delta_{3,1,x}^{*(2)}=\bar f_8^{(2)}/2$, and
	$\Delta_{3,1,y}^{*(2)}=\bar f_9^{(2)}/2$ for the second-order terms. Here,
	$\bar f_k^{(s)}$ denotes the $s$th-order CE contribution to the $k$th central
	moment. The explicit expressions of the Burnett-order components are lengthy
	and are not repeated here; they can be found in Ref.~\cite{wu2025burnett}.
	These relations provide the hydrodynamic basis for the model hierarchy and the
	adaptive coupling procedure: lower-order models retain the moments they can
	resolve, while the higher-order D2V25 model supplies the additional
	Burnett channels needed to describe strong gradients, rarefaction, and
	force-induced non-equilibrium effects.
	
	The same central-moment framework also provides a direct kinetic measure of
	TNE effects. Let $f_i^{\mathrm{neq}}=f_i-f_i^{\mathrm{eq}}$ and
	$\mathbf v_i^*=\mathbf v_i-\mathbf u$. A general non-equilibrium central moment
	is defined as
	\begin{equation}
		\bm{\Delta}_{m,n}^{*}
		=\sum_i\left(\frac{1}{2}\right)^{1-\delta_{mn}}
		f_i^{\mathrm{neq}}
		\overbrace{\mathbf v_i^*\mathbf v_i^*\cdots\mathbf v_i^*}^{n}
		\left(|\mathbf v_i^*|^2+\eta_i^2\right)^{(m-n)/2}
		\text{,}
		\label{Delta_mn_rewritten}
	\end{equation}
	where the subscripts $m$ and $n$ indicate the moment order and tensor rank,
	respectively, and $\delta_{mn}$ is the Kronecker delta. In particular,
	\begin{align}
		\bm{\Delta}_{2}^{*}
		&= \sum_i f_i^{\mathrm{neq}}\mathbf{v}_i^*\mathbf{v}_i^*
		\text{,}
		\label{eq:Delta_2} \\
		\bm{\Delta}_{3,1}^{*}
		&= \sum_i \frac{1}{2} f_i^{\mathrm{neq}}
		\left(|\mathbf{v}_i^*|^2 + \eta_i^2\right) \mathbf{v}_i^*
		\text{,}
		\label{eq:Delta_31} \\
		\bm{\Delta}_{3}^{*}
		&= \sum_i f_i^{\mathrm{neq}}
		\mathbf{v}_i^* \mathbf{v}_i^* \mathbf{v}_i^*
		\text{,}
		\label{eq:Delta_3} \\
		\bm{\Delta}_{4,2}^{*}
		&= \sum_i \frac{1}{2} f_i^{\mathrm{neq}}
		\left(|\mathbf{v}_i^*|^2 + \eta_i^2\right)
		\mathbf{v}_i^* \mathbf{v}_i^*
		\text{,}
		\label{eq:Delta_42} \\
		\bm{\Delta}_{5,3}^{*}
		&= \sum_i \frac{1}{2} f_i^{\mathrm{neq}}
		\left(|\mathbf{v}_i^*|^2 + \eta_i^2\right)
		\mathbf{v}_i^* \mathbf{v}_i^* \mathbf{v}_i^*
		\text{.}
		\label{eq:Delta_53}
	\end{align}
	Among these quantities, the second-order tensor $\bm{\Delta}_{2}^{*}$
	characterizes the viscous stress tensor and the non-organized momentum flux,
	whereas the vector $\bm{\Delta}_{3,1}^{*}$ is associated with the heat flux and
	the non-organized energy flux. The third-order tensor $\bm{\Delta}_{3}^{*}$,
	the contracted fourth-order tensor $\bm{\Delta}_{4,2}^{*}$, and the contracted
	fifth-order tensor $\bm{\Delta}_{5,3}^{*}$ further quantify higher-order TNE
	beyond the NS description~\cite{zhang2016kinetic}.

	\subsection{Adaptive spatiotemporal coupling}
	\label{sec:adaptivity}
	
	The Euler-, NS-, and Burnett-level DBMs represent progressively higher levels of TNE. A single DBM applied uniformly in space and time therefore cannot provide the most economical and accurate description throughout the entire evolution. To address this issue, we introduce a multiscale coupling strategy that combines D2V9, D2V16, and D2V25. The model level is selected according to the local degree of non-equilibrium, quantified by the local $\mathrm{Kn}$. Nearly equilibrium regions are described by the Euler-level D2V9, weakly non-equilibrium regions by the NS-level D2V16, and strongly non-equilibrium regions by the Burnett-level D2V25. Thus, the kinetic resolution is increased only where additional non-equilibrium information is physically required. 
	
	The $\mathrm{Kn}$ is usually used to describe the TNE intensity. It is defined as $\mathrm{Kn}=\lambda/{L_\rho}$,
	where $\lambda=c_s/S_\mu$ denotes the estimated mean free path, $c_s=\sqrt{\gamma T/m}$ the local sound speed, $\gamma$ the ratio of specific heats, $T$ the local temperature, $m$ the particle mass, and $S_\mu$ the relaxation rate associated with the viscous momentum transport. The characteristic length $L_\rho=\rho/|\nabla\rho|$ is defined from the local density $\rho$ and its gradient $\nabla\rho$. When $|\nabla\rho|$ is negligible, $L_\rho$ is assigned a sufficiently large value to avoid division by zero, resulting in $\mathrm{Kn}\approx 0$. Let $\mathrm{DVM}$ denote the discrete velocity model selected at a given location and time. To illustrate the adaptive strategy, we adopt the following model assignment based on the local $\mathrm{Kn}$:
	\begin{equation}
		\mathrm{DVM}=
		\begin{cases}
			\mathrm{D2V9}, & \mathrm{Kn}<0.001,\\[2pt]
			\mathrm{D2V16}, & 0.001\leq \mathrm{Kn}<0.01,\\[2pt]
			\mathrm{D2V25}, & \mathrm{Kn}\geq 0.01.
		\end{cases}
		\label{eq:model_selection}
	\end{equation}
	It should be emphasized that the thresholds in Eq.~\eqref{eq:model_selection} are not universal boundaries between conventional Knudsen regimes but are chosen specifically for the present framework. This criterion retains the lowest-order model in near-equilibrium regions, increases the resolution for moderate non-equilibrium, and restricts the Burnett-level model to the most demanding flow regions.
	
	The coupling is implemented in both time and space. In the temporal strategy, the entire computational domain is advanced with one selected model at a given stage, and the model level is increased or decreased as the non-equilibrium intensity (such as $\mathrm{Kn}$) of the flow evolves. This staged procedure is suitable for flows in which the dominant non-equilibrium structure changes primarily with time, such as the transient evolution of a stationary shock-wave propagation toward its final state. In the spatial strategy, different grid cells can employ different models. The model assignment of each cell is updated according to its non-equilibrium state, so that low-order models are retained in smooth regions, whereas higher-order models are concentrated near sharp interfaces, large gradients, and other dynamically active structures. Both strategies use the same information-transfer mechanism and can therefore be formulated within a unified central-moment framework. 
	
	\begin{figure}[t]
		\centering
		\includegraphics[width=0.8\textwidth]{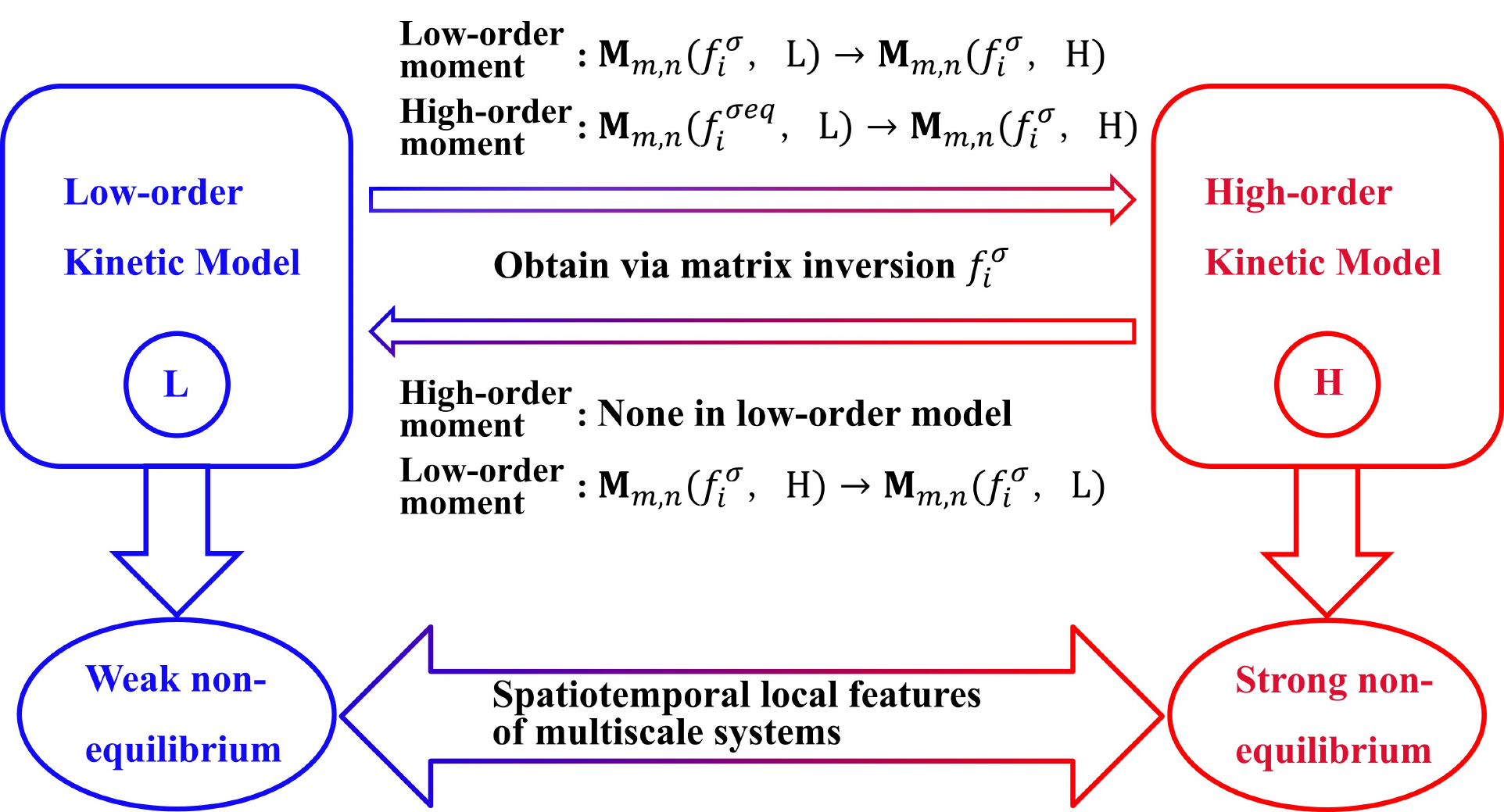}
		\caption{Schematic of information transfer between lower- and higher-order discrete Boltzmann models. The common low-order central moments are transferred directly, whereas the newly activated high-order moments are supplied by the corresponding equilibrium moments. The distribution function is then reconstructed through the inverse transformation between central-moment and velocity spaces}
		\label{Fig02}
	\end{figure}
	
	Let $L$ and $H$ denote a lower- and a higher-order model, and let $n_L$ and $n_H$ denote the numbers of central moments retained by these two models, respectively, with $n_L<n_H$. At a coupling update from $L$ to $H$, the central moments already resolved by the lower-order model are preserved, whereas the newly introduced higher-order moments are evaluated from the equilibrium distribution associated with the same macroscopic state $(\rho,\mathbf{u},T)$:
	\begin{equation}
		\bar{f}_{k}^{(H)}=
		\begin{cases}
			\bar{f}_{k}^{(L)}, & 1\leq k\leq n_L,\\[2pt]
			\bar{f}_{k}^{\mathrm{eq}(H)}, & n_L<k\leq n_H.
		\end{cases}
		\label{eq:coupling_low_to_high}
	\end{equation}
	Here, $\bar{f}_{k}^{(L)}$ denotes the $k$th central moment represented by the lower-order model, while $\bar{f}_{k}^{\mathrm{eq}(H)}$ denotes the corresponding equilibrium central moment of the higher-order model. The additional moments are initialized from equilibrium because they are not represented by the lower-order model. For a transition in the reverse direction, the higher-order moments that cannot be represented by the lower-order model are discarded, while the common lower-order moments are transferred directly:
	\begin{equation}
		\bar{f}_{k}^{(L)}=\bar{f}_{k}^{(H)},
		\, 1\leq k\leq n_L.
		\label{eq:coupling_high_to_low}
	\end{equation}
	After the moment transfer, the complete central-moment vector of the target model is reconstructed in its velocity space through the corresponding inverse transformation:
	\begin{equation}
		\mathbf{f}^{(H)}
		=\mathbf{C}_{H}^{-1}\cdot\bar{\mathbf{f}}^{(H)},
		\label{eq:coupling_reconstruction1}
	\end{equation}
	\begin{equation}
		\mathbf{f}^{(L)}
		=\mathbf{C}_{L}^{-1}\cdot\bar{\mathbf{f}}^{(L)},
		\label{eq:coupling_reconstruction2}
	\end{equation}
	where $\mathbf{C}_{H}$ and $\mathbf{C}_{L}$ are the transformation matrices that map the velocity-space distribution functions of the higher- and lower-order models to their respective central-moment spaces. This procedure preserves the kinetic information common to the two models and supplies the additional moments required by the higher-order description without introducing an independent interpolation step between incompatible velocity spaces.
	
	The complete information-transfer process is illustrated in Fig.~\ref{Fig02}. When the flow evolves from a weakly non-equilibrium state to a strongly non-equilibrium state, the lower-order model passes its resolved moments to the higher-order model, and the unresolved moments are initialized from the local equilibrium state. When the system returns toward equilibrium, the higher-order model transfers its common low-order moments back to the lower-order model. Consequently, the coupling follows the physical evolution of the flow while avoiding the uniform use of the most expensive model. The resulting strategy retains the appropriate kinetic resolution in both temporally evolving and spatially localized non-equilibrium regions, thereby combining the accuracy of higher-order DBM with the efficiency of adaptive model selection.
	
	\section{Verification and validation}\label{III}
	
	In this section, five benchmark cases are arranged from lower to higher physical complexity to validate the proposed multiscale framework. Couette flow and the Sod shock tube are first used to assess the new Burnett-level D2V25 model in smooth transport and discontinuous wave regimes. A free falling problem under uniform gravity is then employed to verify the external force formulation and the associated conservation properties. Finally, the shock-wave propagation and RT instability problems are used to examine the temporal and spatial coupling strategies in strongly non-equilibrium settings. For all simulations, the temporal derivative is advanced using the second-order Runge--Kutta scheme~\cite{chuandong2022simplified}, and the spatial derivative is discretized using the second-order non-oscillatory, non-free-parameter dissipation finite-difference scheme~\cite{zhang1991nnd}.
	
	\subsection{Couette flow}
	\label{sec:couette}
	
	We first consider Couette flow, a canonical benchmark for compressible solvers and a natural starting point for validating the new Burnett-level D2V25 model. The problem probes coupled momentum and heat transport in a setting where the theoretical solutions are available in closed form, making it well suited for testing the consistency of the present central-moment formulation. The initial field is uniform with $(\rho, T, u_x, u_y) = (1.0, 1.0, 0.0, 0.0)$, while the upper plate moves at $u_0 = 0.1$ and the lower plate remains stationary. The wall temperature is fixed at $T_0 = 1.0$, and the plate spacing is $H = 0.2$. Periodic boundary conditions are prescribed in the $x$ direction, and the second-order extrapolation is applied at the top and bottom walls. The transient velocity profile and the steady temperature distribution are given by 
	
	\begin{equation}
		u_x = \frac{y}{H}u_0 + \frac{2}{\pi}u_0 \sum_{n=1}^{\infty} \left[ \frac{(-1)^n}{n} \exp\left(-n^2 \frac{\pi^2 \mu t}{\rho H^2} \right) \sin\left(\frac{n\pi y}{H}\right) \right],
		\label{eq:couette_ux}
	\end{equation}
	\begin{equation}
		T = T_0 + \frac{\mu}{2\kappa} u_0^2 \frac{y}{H} \left(1 - \frac{y}{H}\right).
		\label{eq:couette_T}
	\end{equation}
	
	\begin{figure}
		\begin{center}
			\includegraphics[width=0.5\textwidth]{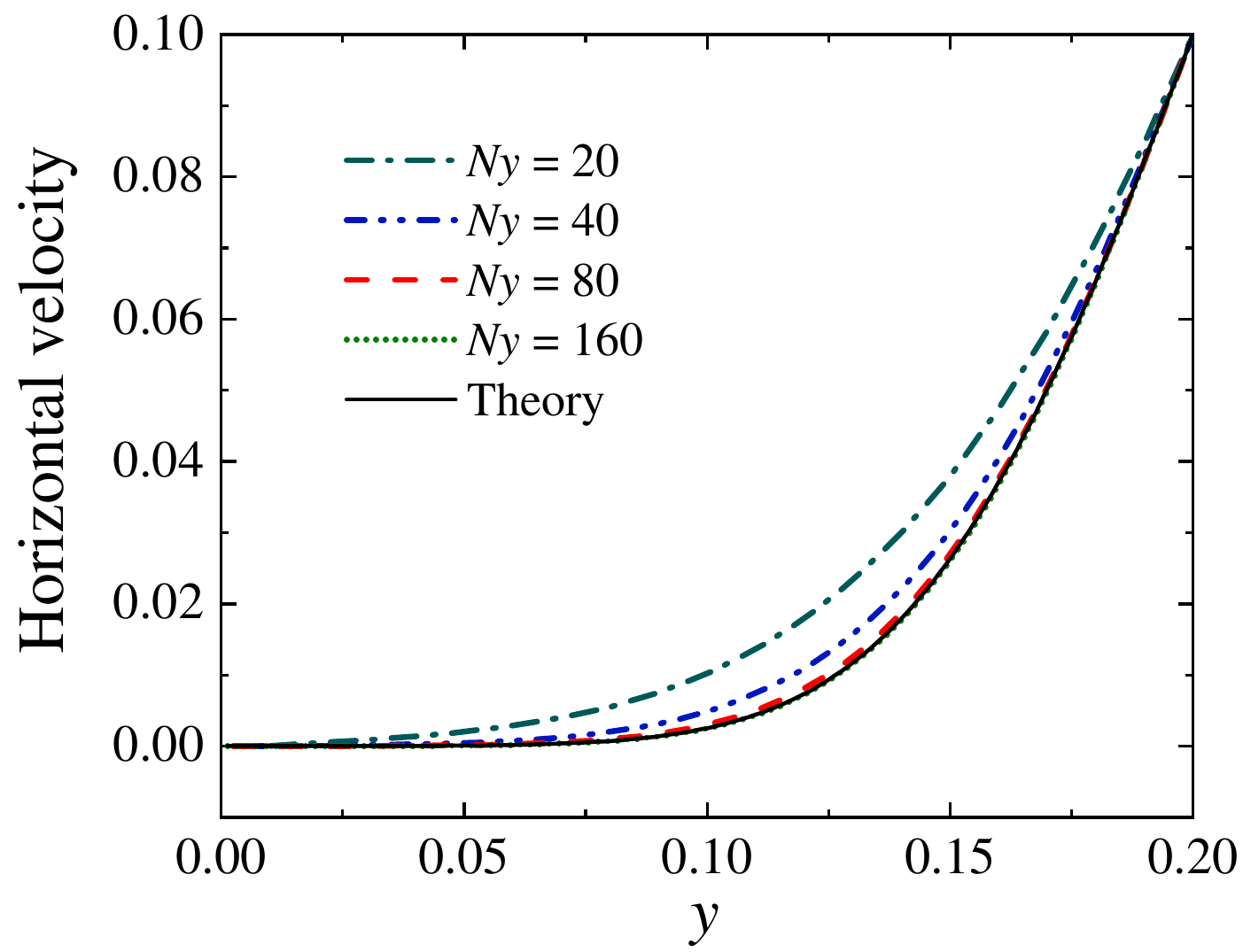}
		\end{center}
		\caption{Grid-independence test for the steady-state streamwise-velocity profiles at different spatial resolutions.}
		\label{Fig03}
	\end{figure}
	
	Grid independence tests are performed first to ensure that the numerical results are not contaminated by insufficient resolution. Figure~\ref{Fig03} compares the steady-state temperature profiles computed on four successively refined meshes ($N_y = 20$, $40$, $80$, and $160$) at a fixed specific heat ratio $\gamma = 3/2$ and a fixed time step $\Delta t = 1.0\times10^{-4}$. The coarsest grid shows visible deviation near the channel center, whereas the solutions on the finer meshes converge rapidly toward the theoretical profile. The results on the $N_y=80$ and $N_y=160$ grids are quite close to each other, indicating that the spatial resolution has become sufficient for this problem. 
	
	\begin{figure}
		\begin{center}
			\includegraphics[width=0.5\textwidth]{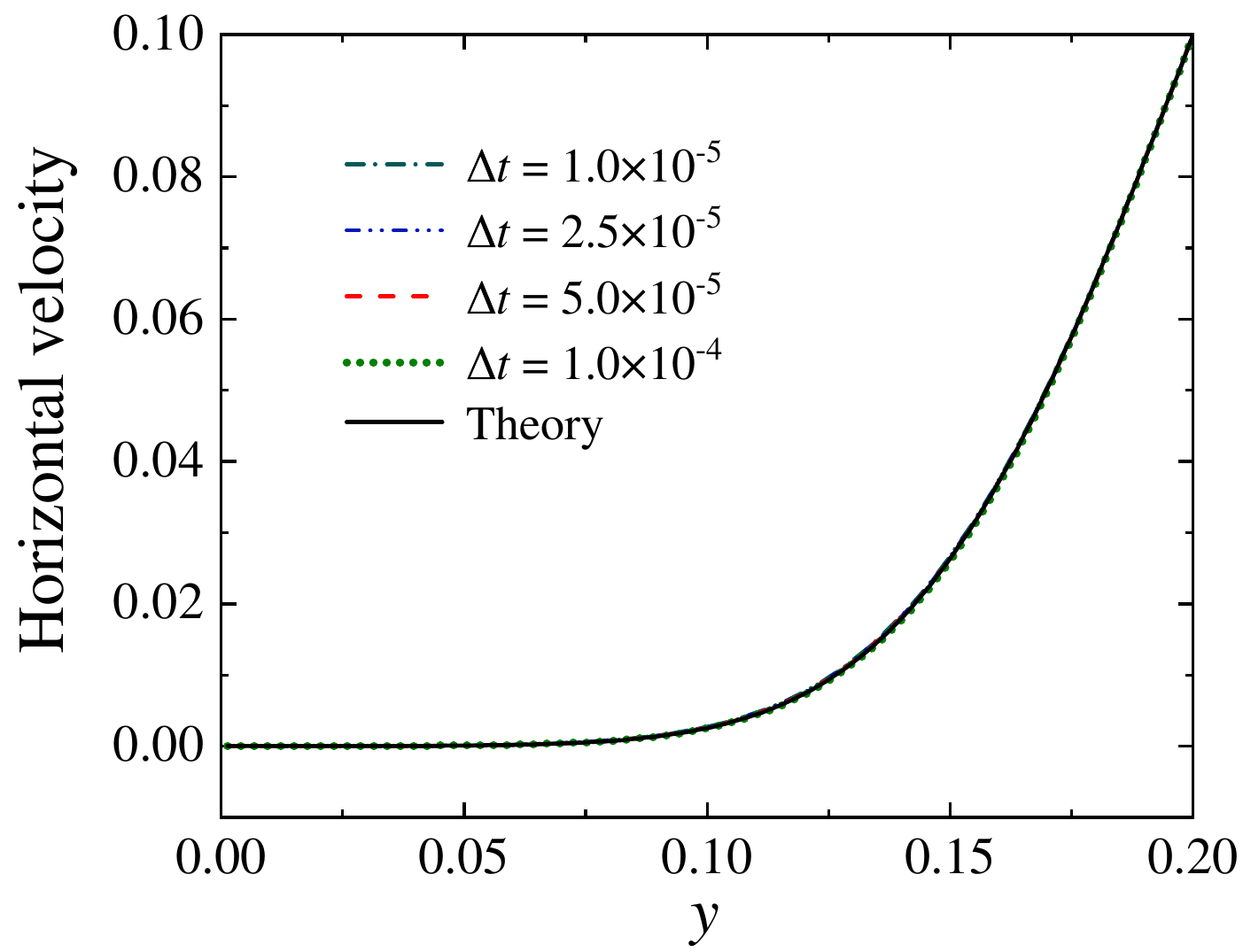}
		\end{center}
		\caption{Time-step independence test for the steady-state streamwise-velocity profiles.}
		\label{Fig04}
	\end{figure}
	
	The temporal resolution is examined in the same manner. Figure~\ref{Fig04} shows the steady-state temperature profiles obtained with different time steps ($\Delta t = 1.0\times10^{-5}$, $2.5\times10^{-5}$, $5.0\times10^{-5}$, and $\Delta t = 1.0\times10^{-4}$) at $\gamma = 3/2$ on the sufficiently refined $N_y = 160$ grid. As shown in Fig.~\ref{Fig04}, these temperature profiles are almost identical. This confirms that all the chosen temporal steps are small enough to produce accurate results, and $\Delta t = 1.0\times10^{-4}$ is therefore adopted in the remaining Couette flow simulations for efficiency.
	
	\begin{figure}
		\begin{center}
			\includegraphics[width=0.5\textwidth]{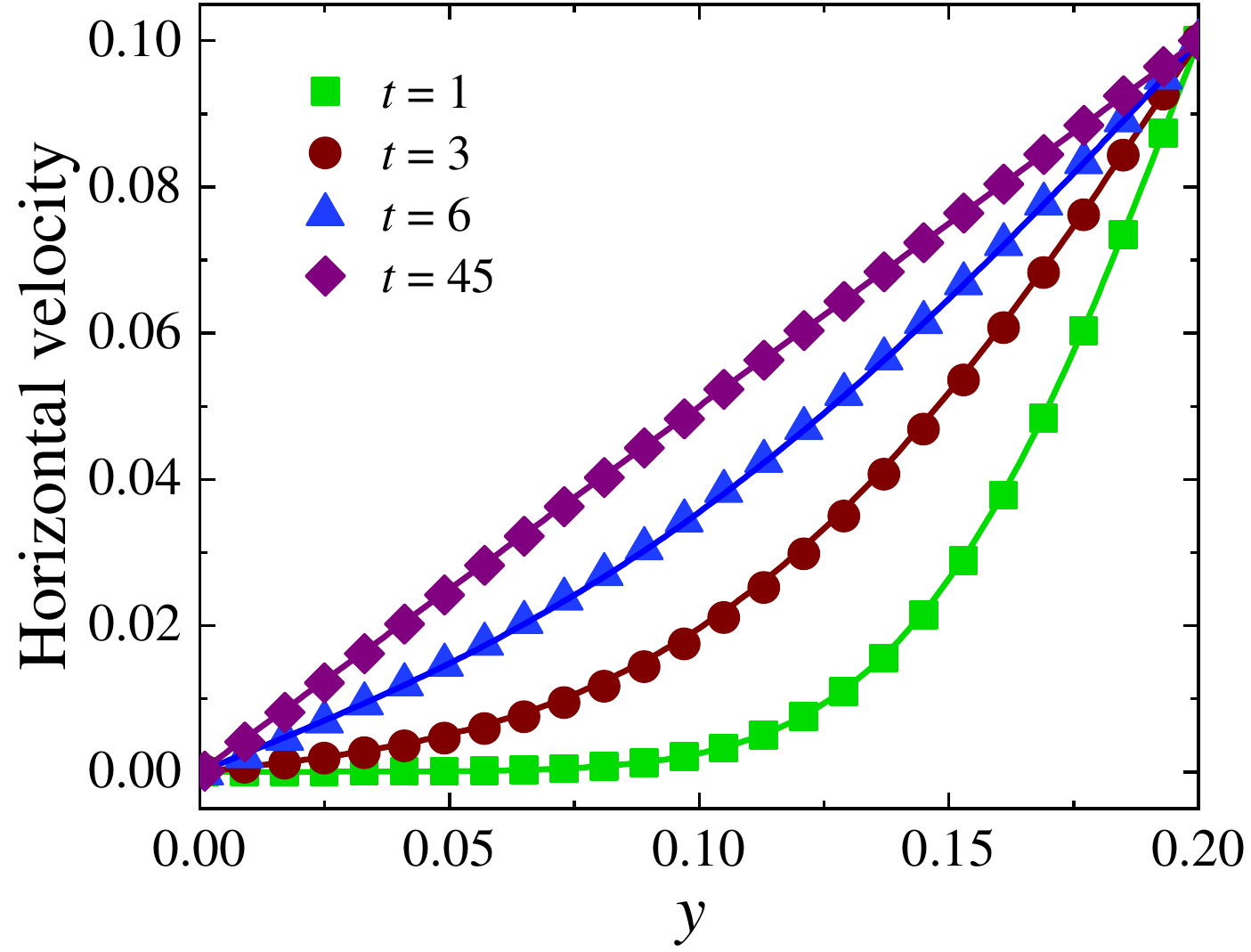}
		\end{center}
		\caption{Distribution of the horizontal velocity along the $y$-direction during the evolution of the thermal Couette flow at four different time instants with $\gamma = 3/2$ and $\Pr = 1$. Symbols denote CDBM results and solid lines represent the theoretical solutions given by Eq.~(\ref{eq:couette_ux})}
		\label{Fig05}
	\end{figure}
	
	Figure~\ref{Fig05} displays the horizontal velocity profile as a function of $y$ at four representative instants, $t = 1$, $3$, $6$, and $45$, for the case $\gamma = 3/2$ and $\Pr = 1$. The symbols denote the CDBM results, while the solid lines represent the analytical solutions given by Eq.~(\ref{eq:couette_ux}). At the earliest instant, momentum has diffused only a short distance from the moving upper plate, leaving the fluid near the lower wall essentially undisturbed; as time proceeds, the momentum boundary layer progressively thickens and the velocity profile evolves from an initially localized shear layer to the nearly linear steady-state distribution. The numerical results coincide with the analytical solution at all reported times, indicating that the model accurately captures the time-dependent momentum diffusion process.
	
	\begin{figure}
		\begin{center}
			\includegraphics[width=0.5\textwidth]{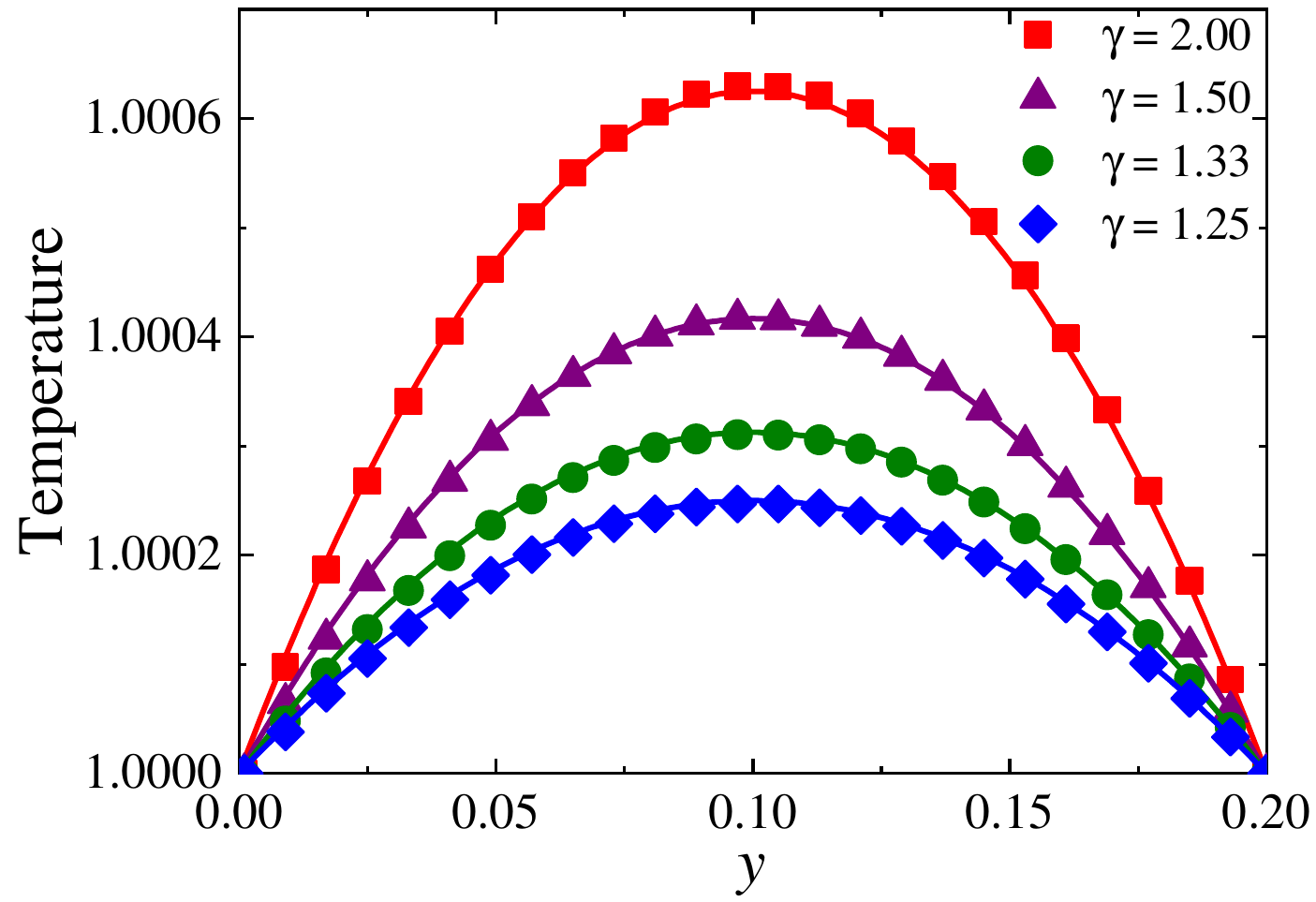}
		\end{center}
		\caption{Temperature distribution along the $y$-direction at steady state for different specific heat ratios ($\gamma = 2.00$, $1.50$, $1.33$, and $1.25$) with $\Pr = 1$. Symbols denote CDBM results and solid lines represent the theoretical solutions}
		\label{Fig06}
	\end{figure}
	
	The flexibility of the CDBM with respect to the specific heat ratio is next assessed. Figure~\ref{Fig06} plots the steady-state temperature distributions along the $y$-direction for $\gamma = 2.00$, $1.50$, $1.33$, and $1.25$ at a fixed Prandtl number $\Pr = 1$. The symbols denote the CDBM results, while the solid lines represent the theoretical solutions given by Eq.~(\ref{eq:couette_T}). The numerical results collapse onto the theoretical curves over the entire range of $\gamma$, demonstrating that the equilibrium temperature distribution is reproduced correctly for gases with different internal degrees of freedom. Specifically, as $\gamma$ increases, the temperature profile retains the same parabolic shape but the peak value at the mid-plane rises moderately, reflecting the stronger conversion of mechanical work into internal energy. The close agreement across all tested $\gamma$ values confirms that the model accurately captures the dependence of the equilibrium temperature distribution on the specific heat ratio.
	
	\begin{figure}
		\begin{center}
			\includegraphics[width=0.5\textwidth]{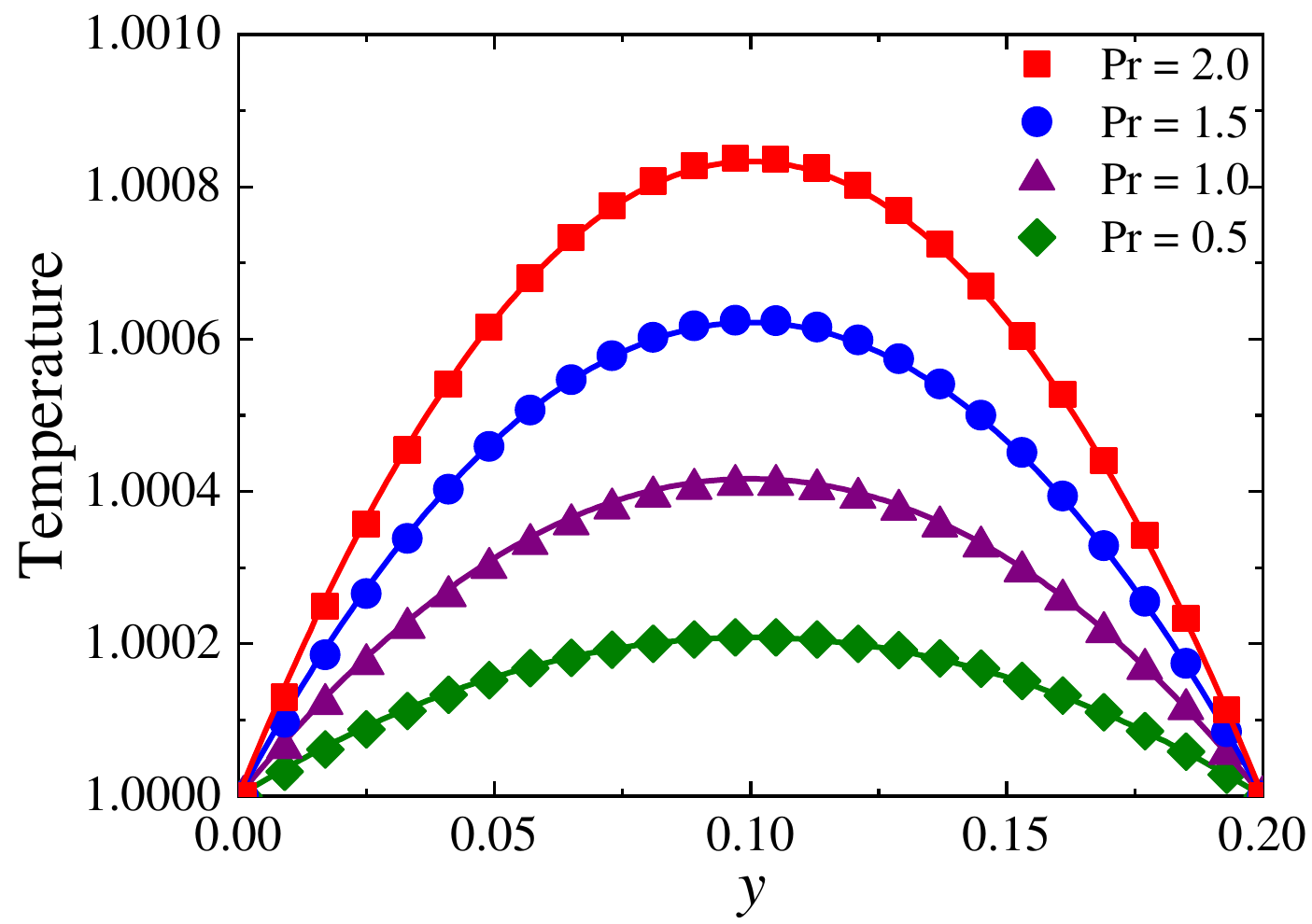}
		\end{center}
		\caption{Temperature distribution along the $y$-direction at steady state for various Prandtl numbers ($\Pr = 2.0$, $1.5$, $1.0$ and $0.5$) with $\gamma = 3/2$. Symbols denote CDBM results and solid lines represent the theoretical solutions}
		\label{Fig07}
	\end{figure}
	
	The dependence of the temperature field on the Prandtl number provides a further test of the independent control of momentum and thermal transport. Figure~\ref{Fig07} shows the steady-state temperature profiles along the $y$-direction for $\Pr = 2.0$, $1.5$, $1.0$, and $0.5$ at a fixed specific heat ratio $\gamma = 3/2$. The symbols denote the CDBM results, while the solid lines represent the theoretical solutions given by Eq.~(\ref{eq:couette_T}). The numerical solutions remain in excellent agreement with the theoretical ones over the entire range. To be specific, as $\Pr$ increases, the peak temperature at the mid-plane rises monotonically, since thermal diffusion weakens relative to viscous dissipation and a larger fraction of the dissipated energy accumulates locally. This behavior confirms that the relaxation rates associated with viscosity and heat conduction are independently regulated in the present framework, allowing the Prandtl number to be tuned without affecting the other transport properties.
	
	\begin{figure}
		\begin{center}
			\includegraphics[width=0.5\textwidth]{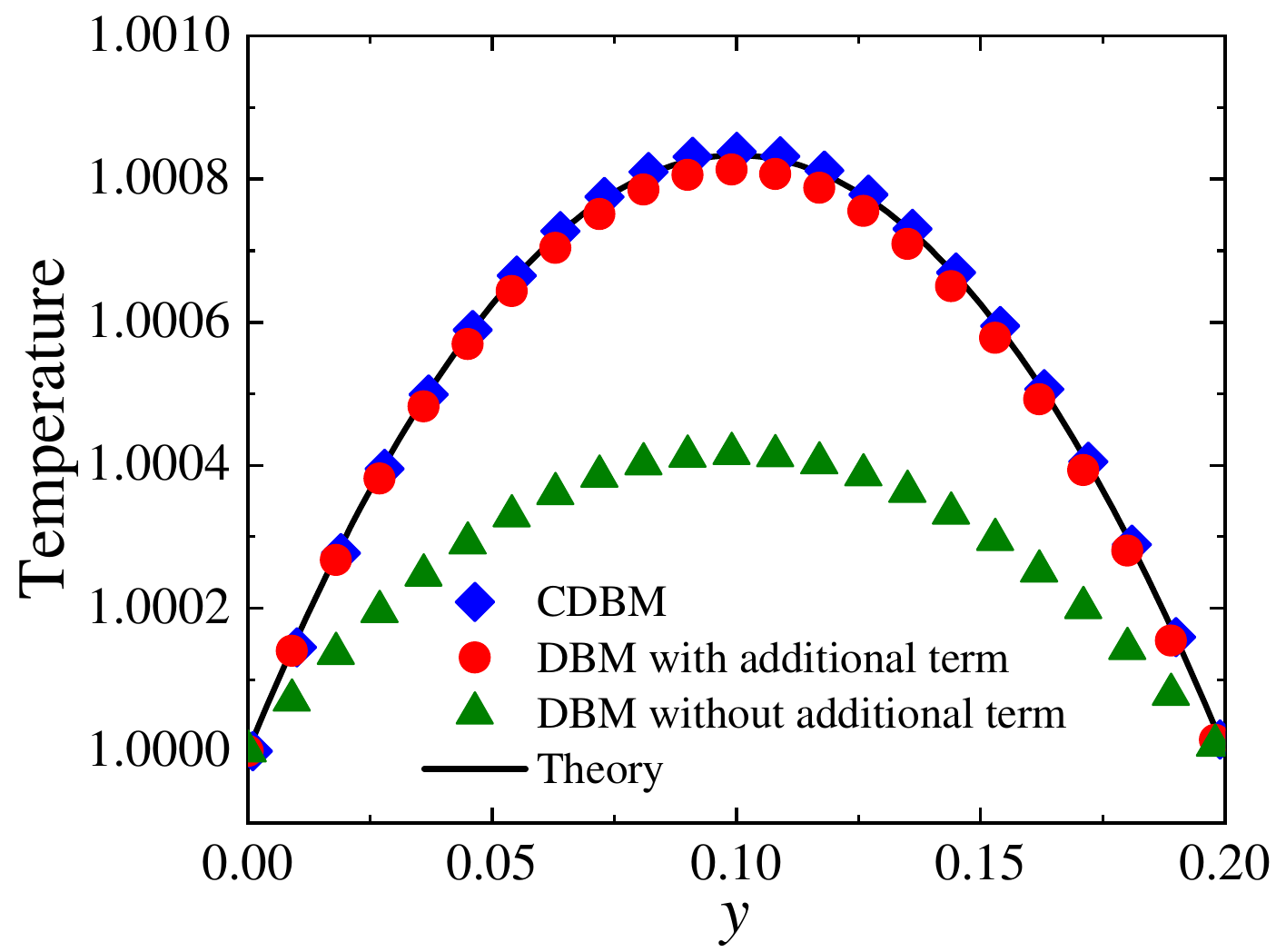}
		\end{center}
		\caption{Comparison of the steady-state temperature distribution along the $y$-direction computed by three different kinetic models for $\Pr = 2$ and $\gamma = 3/2$. Solid diamonds, circles, and triangles represent the results of CDBM, DBM with the correction terms, and DBM without the correction terms, respectively. Solid lines represent the exact solutions}
		\label{Fig08}
	\end{figure}
	
	To highlight the advantage of the central-moment formulation, the present model is compared with the conventional DBM, either with or without the additional correction term. Figure~\ref{Fig08} shows the steady-state temperature distributions along the $y$-direction computed by the three kinetic models for $\Pr = 2$ and $\gamma = 3/2$. The diamonds, circles, and triangles denote the results of the CDBM, the DBM with the correction term, and the DBM without the correction term, respectively, while the solid lines represent the exact solutions. The DBM without the correction term deviates noticeably from the exact temperature distribution, substantially overestimating the temperature rise owing to its inability to independently tune the momentum and thermal transport coefficients. The modified DBM recovers the target profile only after the introduction of an auxiliary modification whose physical basis is extrinsic to the kinetic formulation. By contrast, the CDBM matches the analytical solution to within plotting accuracy without any correction. This result demonstrates that the transport coefficients are consistently recovered directly from the central-moment relaxation structure.
	
	\begin{figure}
		\begin{center}
			\includegraphics[width=0.98\textwidth]{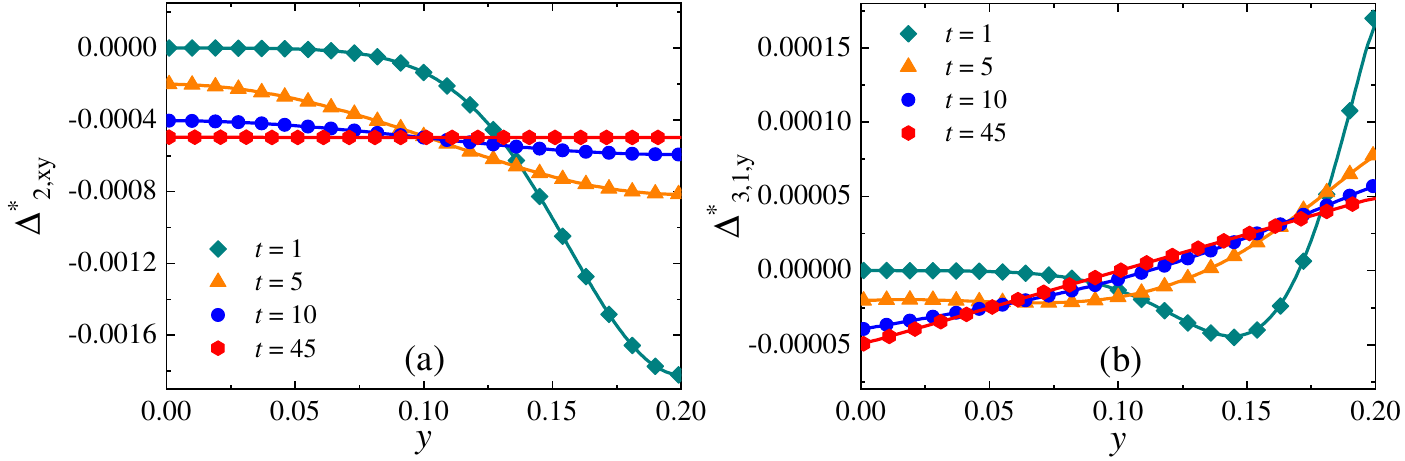}
		\end{center}
		\caption{Vertical distributions of the non-equilibrium quantities (a) $\Delta_{2,xy}^*$ and (b) $\Delta_{3,1,y}^*$ at four time instants $t = 1$, $5$, $10$, and $45$ for $\gamma = 3/2$ and $\Pr = 1$. Symbols denote CDBM results and solid lines represent the corresponding theoretical solutions obtained via CE expansion}
		\label{Fig09}
	\end{figure}
	
	Beyond the macroscopic fields, the CDBM also provides direct access to the non-equilibrium moments, offering a kinetic-level diagnostic with no counterpart in conventional NS solvers. Figure~\ref{Fig09} compares the vertical distributions of (a) $\Delta_{2,xy}^*$ and (b) $\Delta_{3,1,y}^*$ at $t = 1$, $5$, $10$, and $45$ for $\gamma = 3/2$ and $\Pr = 1$, with the symbols and solid lines denoting the CDBM results and the corresponding theoretical solutions obtained via CE expansion, respectively. The agreement is excellent throughout the transient evolution and at steady state. In particular, $\Delta_{2,xy}^*$, which is related to the shear stress, exhibits the strongest variation, as expected for a shear-driven flow, and its force-induced modification is captured correctly by the model. These results confirm that the CDBM resolves both the macroscopic transport and the underlying non-equilibrium structure in a self-consistent manner.
	
	\subsection{Sod shock tube}
	\label{sec:sod}
	
	Next, we examine the performance of the Burnett-level D2V25 CDBM in a discontinuous compressible-flow problem. The Sod shock tube is a canonical Riemann problem in which an initial pressure and density discontinuity generates three characteristic wave structures: a left-propagating rarefaction wave, a contact discontinuity, and a right-propagating shock front. These structures provide a stringent test of the model's ability to resolve sharp macroscopic gradients.
	
	The initial macroscopic states are specified as
	\begin{equation}
		\left\{
		\begin{array}{ll}
			\left(\rho,T,u_x,u_y\right)_L
			=\left(1.0,1.0,0.0,0.0\right),
			& -1.0\leq x\leq 0.0,\\[2pt]
			\left(\rho,T,u_x,u_y\right)_R
			=\left(0.125,0.8,0.0,0.0\right),
			& 0.0<x\leq 1.0,
		\end{array}
		\right.
	\end{equation}
	where the subscripts $L$ and $R$ denote the initial states on the left and right sides of the discontinuity, respectively. The computational domain is discretized by $N_x\times N_y=2000\times1$ grid points with $\Delta x=\Delta y=1.0\times10^{-3}$ and $\Delta t=1.0\times10^{-5}$. The relaxation frequency is set to $S_i=1.0\times10^{4}$. Inflow/outflow boundary conditions are imposed in the $x$ direction, whereas periodic boundary conditions are applied in the $y$ direction.
	
	\begin{figure}[tbp]
		\centering
		\includegraphics[scale=0.45]{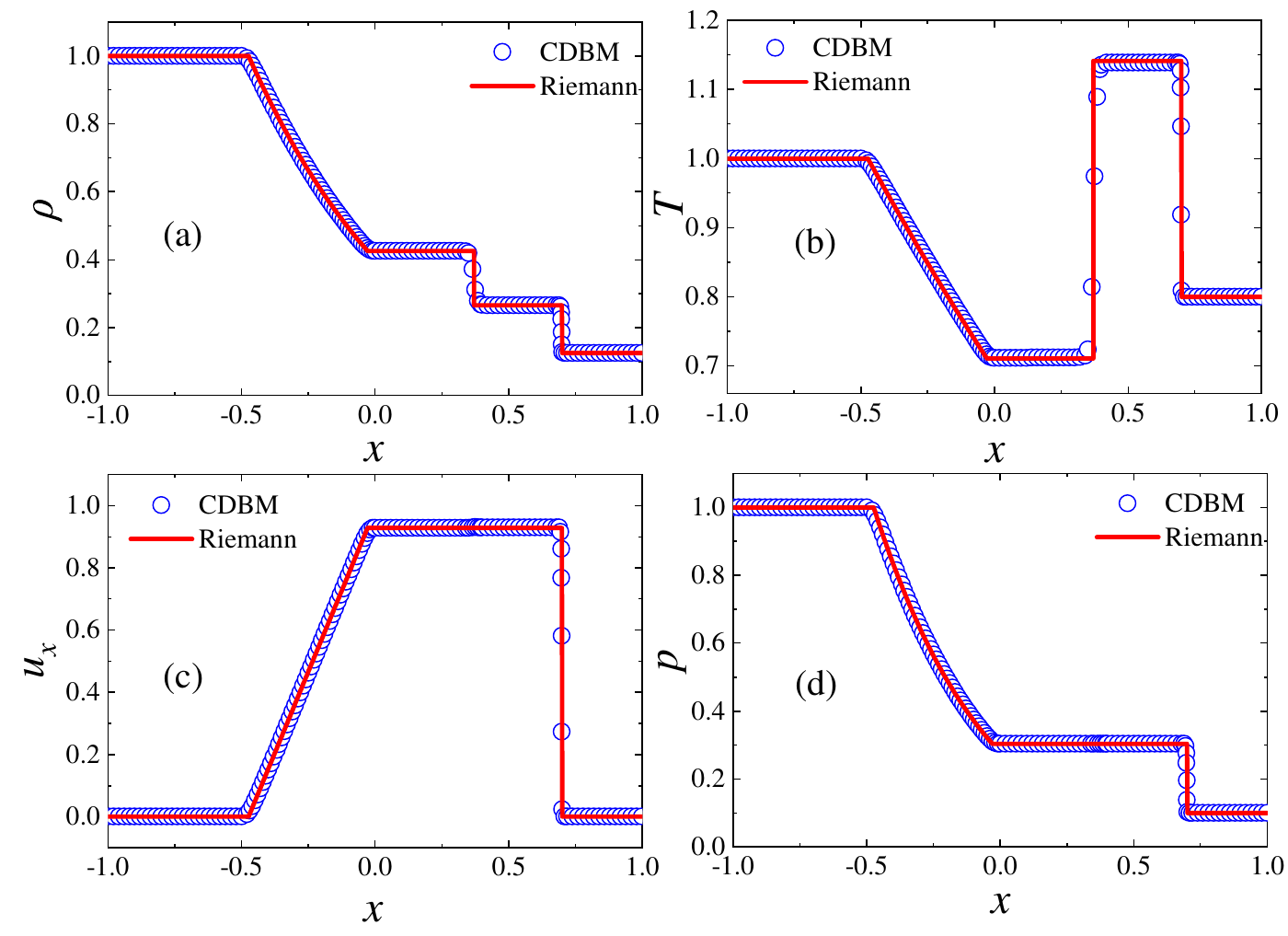}
		\caption{Profiles of (a) density, (b) temperature, (c) horizontal velocity, and (d) pressure in the Sod shock tube at $t=0.4$. Symbols denote the results of the Burnett-level D2V25 CDBM, and solid lines represent the corresponding Riemann solutions}
		\label{Fig10}
	\end{figure}
	
	Figure~\ref{Fig10} illustrates the density, temperature, horizontal velocity, and pressure profiles at $t=0.4$. The three characteristic wave structures are clearly resolved. The rarefaction wave appears on the left side of the tube, the contact discontinuity is located in the intermediate region, and the shock front is formed on the right. The numerical profiles agree closely with the corresponding Riemann solutions over the entire domain, while the shock front is captured sharply without visible post-shock oscillations. This agreement demonstrates that the central-moment D2V25 model accurately reproduces the macroscopic wave structures surrounding the shock and contact discontinuity.
	
	\subsection{Free falling}
	\label{sec:freefall}
	\begin{figure}[tbp]
		\centering
		\includegraphics[width=0.5\textwidth]{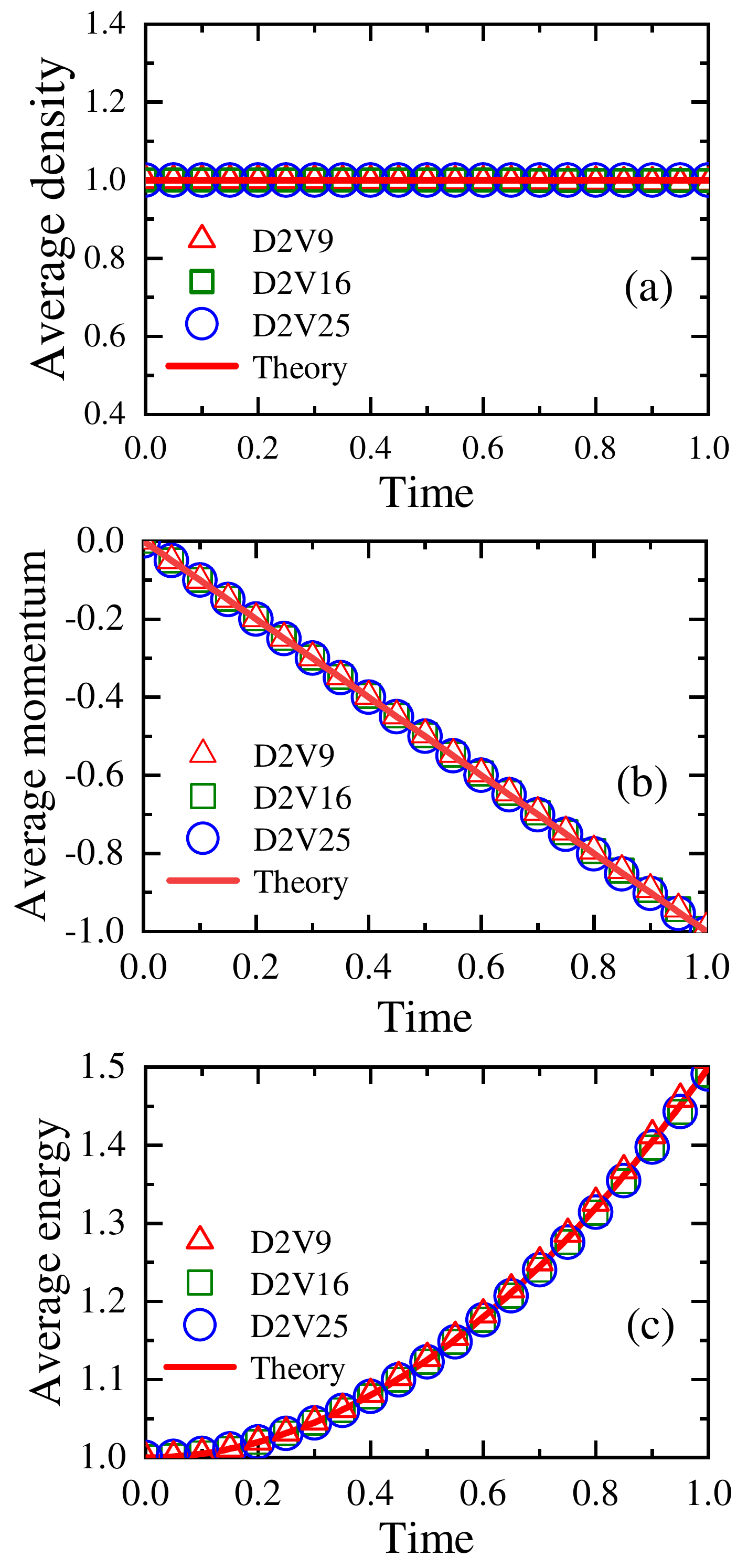}
		\caption{Evolution of the average values of the mass, momentum, and energy in the free falling process with $a_y=-1.0$. Symbols denote the CDBM results, and solid lines denote the corresponding theoretical solutions}
		\label{Fig11}
	\end{figure}
	
	To verify the implementation of the force term, a free falling problem under uniform downward acceleration is considered. The initial state is a spatially uniform quiescent field, $(\rho, T, u_x, u_y) = (1.0, 1.0, 0.0, 0.0)$, and the force term is prescribed by $a_y=-1.0$. Due to the uniformity of the physical field, the computation is performed on a $1\times1$ grid with $\Delta x=\Delta y=10^{-3}$, $\Delta t=10^{-5}$, and $S_i=10^4$, with periodic boundary conditions imposed on all sides. This configuration isolates the force coupling from any spatial complexity and allows the conservation properties to be examined directly.

	Figure~\ref{Fig11}(a)--(c) displays the temporal evolutions of the average density $\langle \rho \rangle_{\mathrm{av}}$, the average momentum $\langle J \rangle_{\mathrm{av}}$, and the average energy $\langle E \rangle_{\mathrm{av}}$ obtained from the three individual velocity models. For a rectangular computational domain of size $L_x\times L_y$, these quantities are defined as
	\begin{equation}
		\langle \rho \rangle_{\mathrm{av}}
		=
		\frac{1}{L_xL_y}
		\iint \rho\,\mathrm{d}x\,\mathrm{d}y,
	\end{equation}
	\begin{equation}
		\langle J \rangle_{\mathrm{av}}
		=
		\frac{1}{L_xL_y}
		\iint \rho |\mathbf{u}|\,\mathrm{d}x\,\mathrm{d}y,
	\end{equation}
	\begin{equation}
		\langle E \rangle_{\mathrm{av}}
		=
		\frac{1}{L_xL_y}
		\iint E\,\mathrm{d}x\,\mathrm{d}y,
	\end{equation}
	where integrals are evaluated over the entire computational domain. The average density remains constant throughout the simulation, while the average momentum and average energy evolve exactly as dictated by the external force. The numerical results coincide with the analytical solutions, confirming that the central-moment force coupling is implemented consistently and that the discrete conservation laws are satisfied to machine precision.
	
	\subsection{Shock-wave propagation}
	\label{sec:shock1d}
	
	The shock-wave propagation problem is used to assess the temporal coupling strategy across the three discrete velocity models, D2V9, D2V16, and D2V25, which are at the Euler-, NS-, and Burnett-levels, respectively. The shock-wave propagation is characterized by sharp macroscopic gradients and pronounced non-equilibrium effects. It therefore provides a suitable test of whether the model hierarchy can adjust the kinetic resolution according to the evolving flow state. The upstream and downstream states satisfy the Rankine--Hugoniot jump relations:
	\begin{equation}
		\left\{
		\begin{array}{l}
			\left( \rho, T, u_x, u_y \right)_L
			= \left( 2.67, 1.6875, 0.74, 0.0 \right), \\
			\left( \rho, T, u_x, u_y \right)_R
			= \left( 1.0, 1.0, 0.0, 0.0 \right).
		\end{array}
		\right.
	\end{equation}
	The three individual velocity models and the temporally coupled configuration are simulated under identical physical and numerical conditions until the shock structure reaches a steady state.
	
	\begin{figure}
		\begin{center}
			\includegraphics[width=0.99\textwidth]{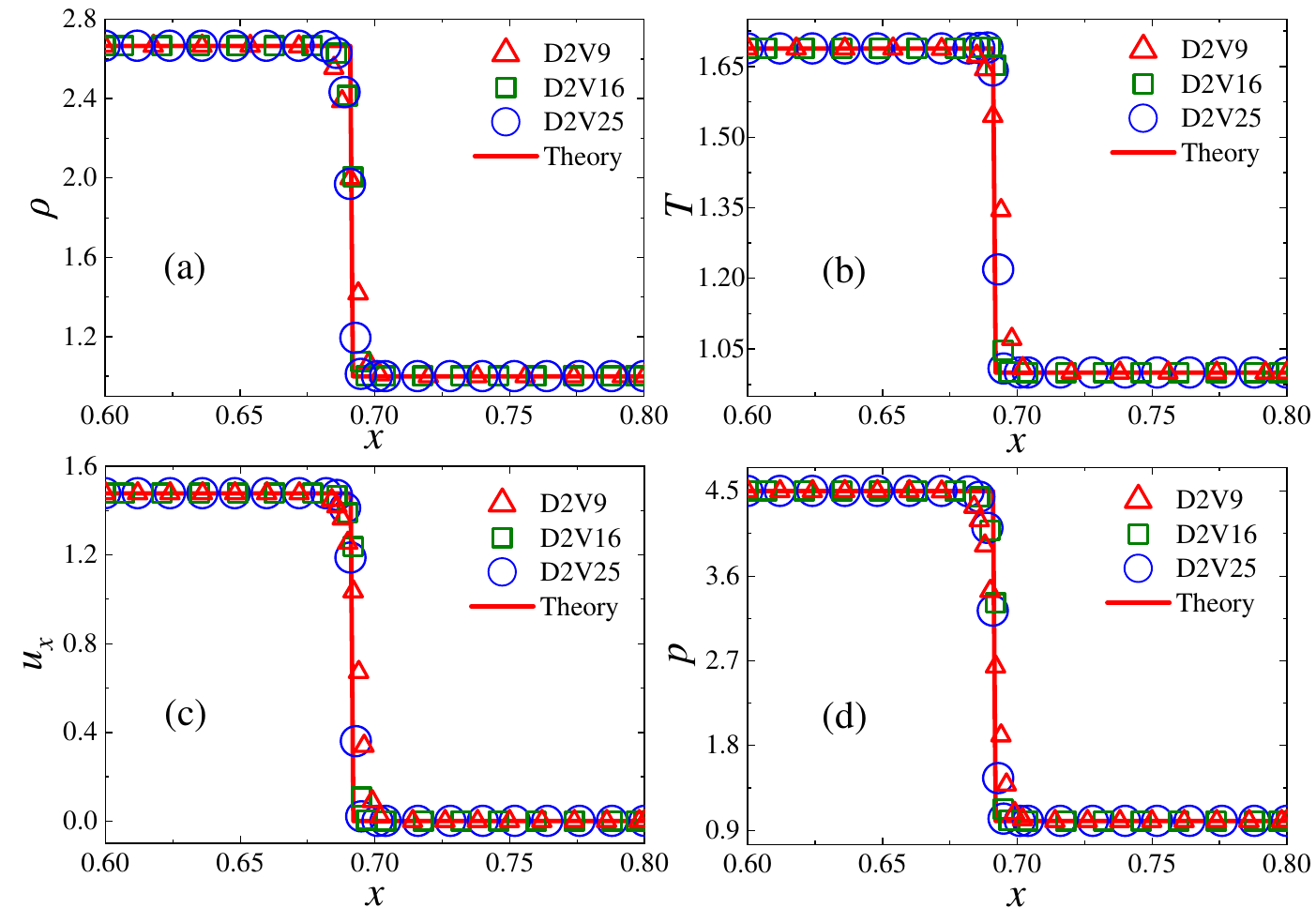}
		\end{center}
		\caption{Profiles of (a) density, (b) temperature, (c) horizontal velocity, and (d) pressure for the shock-wave propagation problem at $t=0.25$. Results obtained with individual models D2V9, D2V16, and D2V25 are compared with the corresponding theoretical solutions}
		\label{Fig12}
	\end{figure}
	
	Figure~\ref{Fig12} compares the shock profiles obtained with the three individual velocity models at $t=0.25$. All three models reproduce the main Riemann-wave structure, including the rarefaction wave, contact discontinuity, and shock front. The D2V9 model captures the overall variation of the macroscopic fields, but its profiles are more diffuse near the shock and contact regions. The D2V16 model provides a sharper representation of these structures and gives better agreement with the theoretical solution. The D2V25 model achieves the closest agreement, particularly in the regions with strong gradients and pronounced non-equilibrium effects. These results demonstrate the progressive improvement in shock resolution obtained by increasing the kinetic resolution from the Euler level to the Burnett-level.
	
	Next, the temporal coupling strategy is implemented through three successive stages over the shock-evolution interval. At each stage, one discrete velocity model is applied to the entire computational domain. During the early stage, $0\leq t\leq0.05$, the D2V9 model is used to advance the solution efficiently. During the intermediate stage, $0.05<t\leq0.15$, the model is switched to D2V16. During the final stage, $0.15<t\leq0.25$, the D2V25 model is activated to resolve the shock structure at the later stage. Thus, the temporal coupling proceeds sequentially as $\mathrm{D2V9}
	\;\longrightarrow\;
	\mathrm{D2V16}
	\;\longrightarrow\;
	\mathrm{D2V25}$,
	with switching times $t=0.05$ and $t=0.15$. At each switching instant, the distribution function is transferred according to the central-moment coupling procedure, so that the common low-order moments are retained and the higher-order moments required by the newly activated model are reconstructed consistently.

	\begin{figure}
		\begin{center}
			\includegraphics[width=0.99\textwidth]{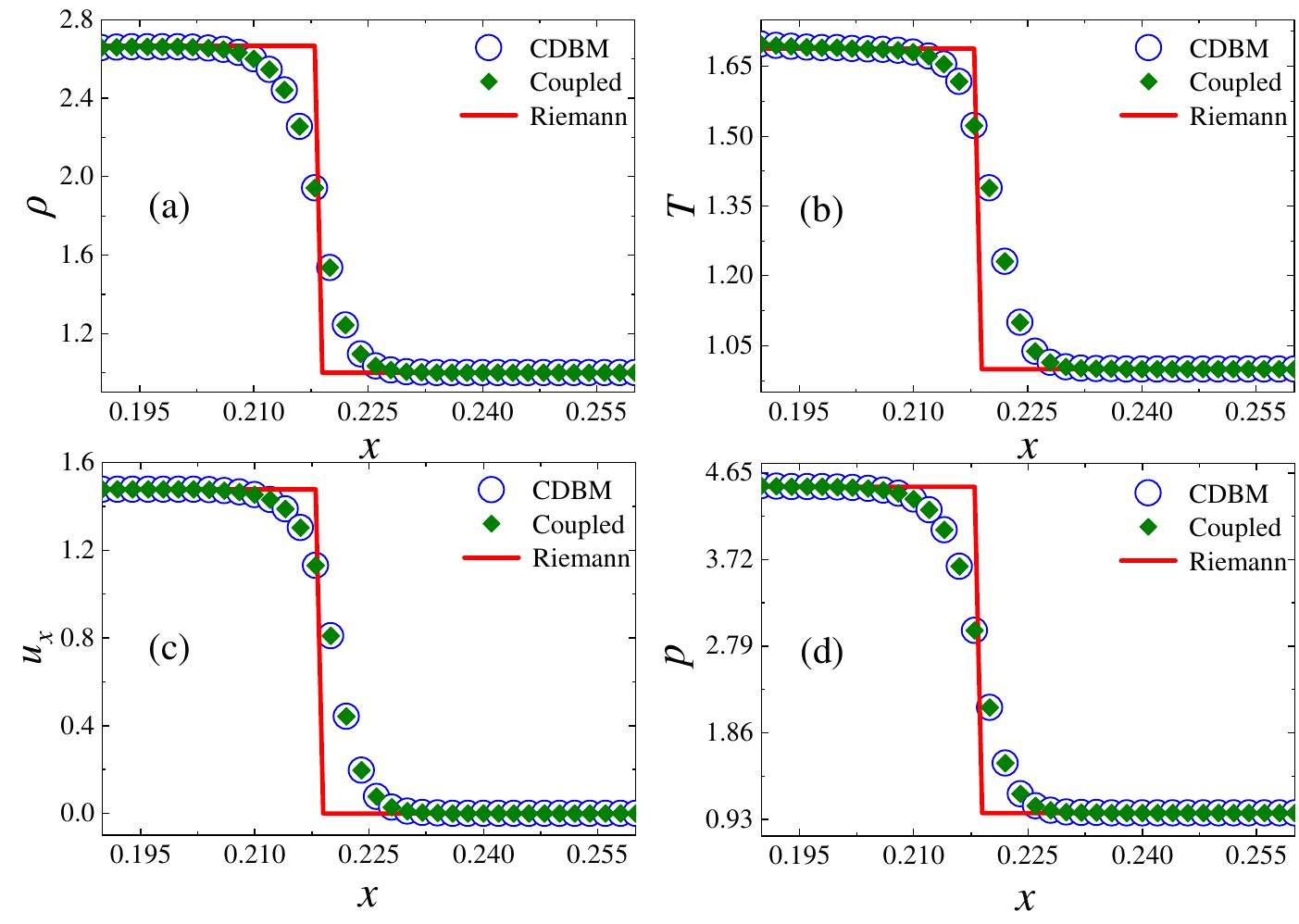}
		\end{center}
		\caption{Profiles of (a) density, (b) temperature, (c) horizontal velocity, and (d) pressure for the shock-wave propagation problem at $t=0.05$. Circles correspond to the uncoupled CDBM with D2V9, diamonds the temporally coupled CDBM, and solid lines the Riemann solutions}
		\label{Fig13}
	\end{figure}
	
	\begin{figure}
		\begin{center}
			\includegraphics[width=0.99\textwidth]{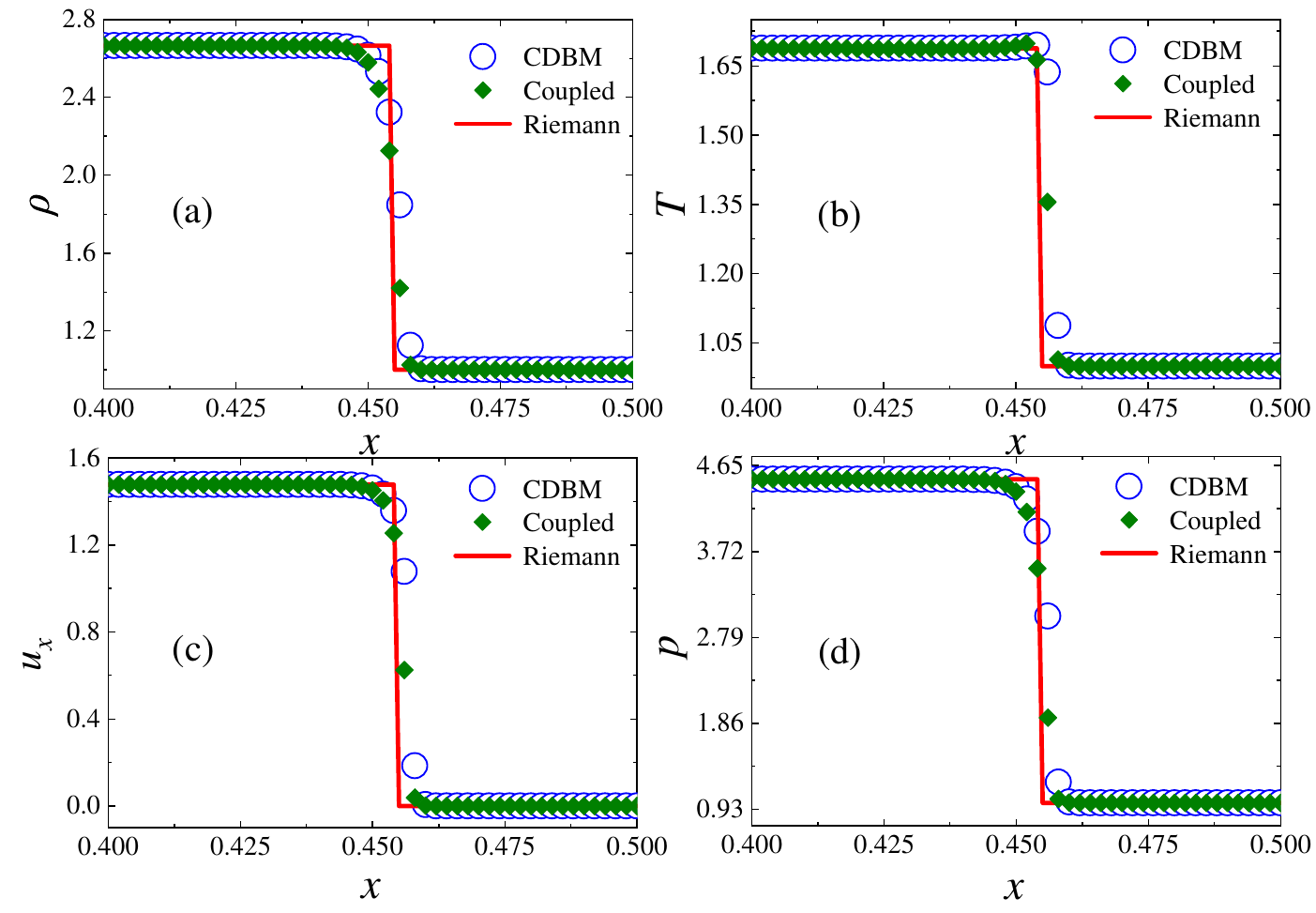}
		\end{center}
		\caption{Profiles of (a) density, (b) temperature, (c) horizontal velocity, and (d) pressure for the shock-wave propagation problem at $t=0.15$. Circles correspond to the uncoupled CDBM with D2V16, diamonds the temporally coupled CDBM, and solid lines the Riemann solutions}
		\label{Fig14}
	\end{figure}
	
	\begin{figure}
		\begin{center}
			\includegraphics[width=0.99\textwidth]{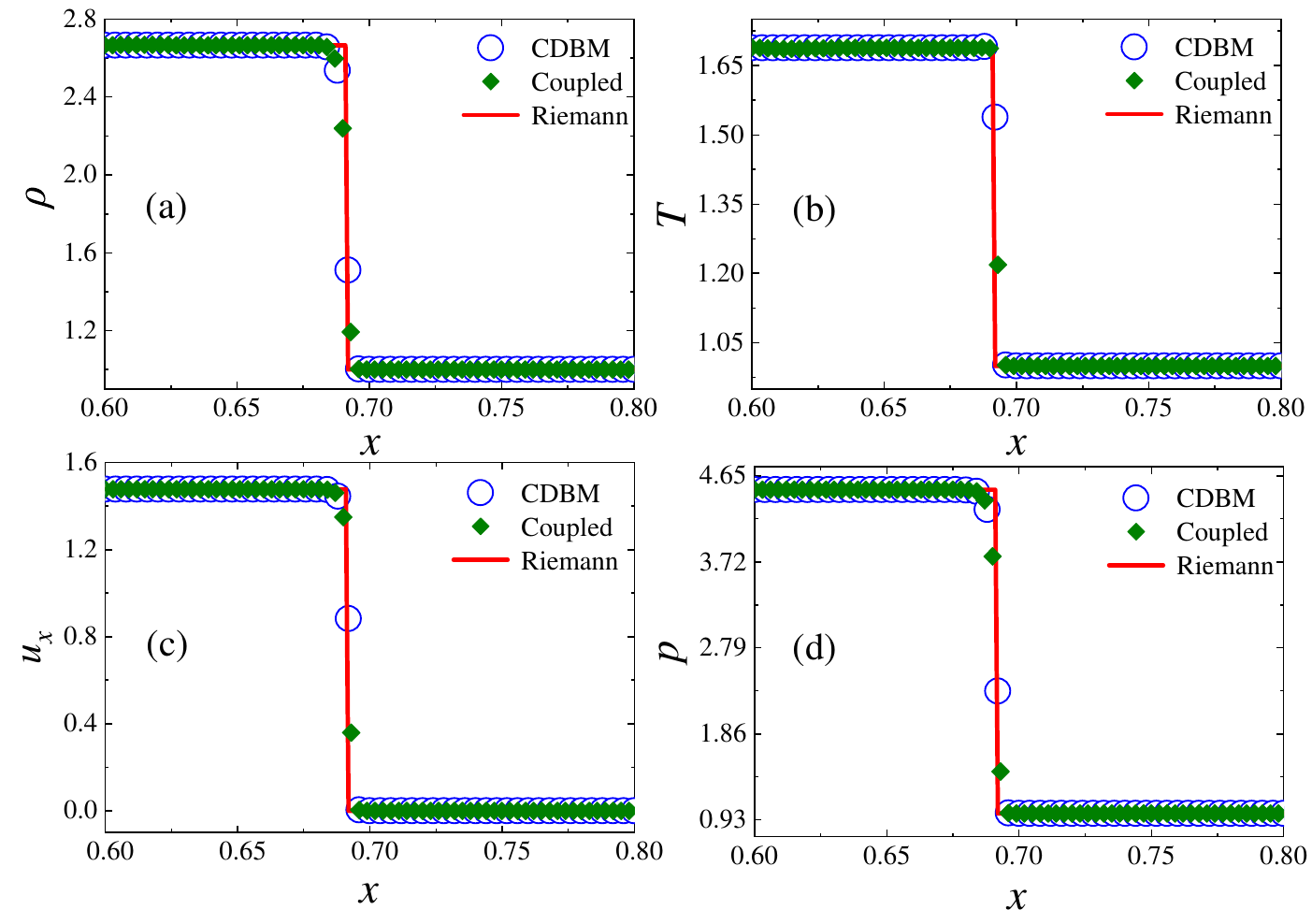}
		\end{center}
		\caption{Profiles of (a) density, (b) temperature, (c) horizontal velocity, and (d) pressure for the shock-wave propagation problem at $t=0.25$. Circles correspond to the uncoupled CDBM with D2V25, diamonds the temporally coupled CDBM, and solid lines the Riemann solutions}
		\label{Fig15}
	\end{figure}
	
	Figures~\ref{Fig13}--\ref{Fig15} exhibit the density, temperature, horizontal velocity, and pressure profiles at the ends of the three temporal-coupling stages. In each figure, circles denote the results obtained without temporal switching, diamonds represent the temporally coupled results, and lines indicate the corresponding Riemann solutions. These comparisons are used to assess both the accuracy of the coupled solution and the effect of model switching at different stages of the shock evolution.
	
	Figure~\ref{Fig13} shows the profiles at $t=0.05$, which corresponds to the end of the first stage based on the D2V9 model. At this time, the rarefaction wave and the developing shock structure are accurately reproduced. The coupled results remain close to the results without temporal switching and agree well with the Riemann solutions, indicating that the low-cost D2V9 model provides sufficient kinetic resolution during the early evolution.
	
	Figure~\ref{Fig14} displays the profiles at $t=0.15$, after the intermediate D2V16 stage. The shock layer has become sharper, and the differences in the density, temperature, velocity, and pressure fields are more pronounced. Nevertheless, the temporally coupled results continue to agree closely with both the reference results and the Riemann solutions. 
	
	Figure~\ref{Fig15} shows the profiles at $t=0.25$, following the final D2V25 stage. The temporally coupled results reproduce the reference profiles over the entire domain and accurately resolve the shock front and contact discontinuity. The close agreement at the final stage confirms that activating D2V25 after the shock structure has fully developed effectively preserves the fine-scale non-equilibrium information required for the final solution. 
	
	Figures~\ref{Fig13}--\ref{Fig15} demonstrate the success of the temporal coupling strategy using such a sequential allocation of kinetic resolution. The D2V9 model provides efficient evolution during the early stage, D2V16 resolves the intermediate shock development, and D2V25 captures the high-order structures at the final stage. The coupled solution therefore maintains the accuracy of the high-order description while avoiding the cost of using D2V25 throughout the entire simulation. 
	
	\subsection{Rayleigh--Taylor instability}
	
	\label{sec:rti}
	The RT instability is a representative multiscale flow problem involving density stratification, interfacial deformation, and buoyancy-driven mixing. A heavy fluid is superposed on a light fluid in a gravitational field, small perturbations on the interface evolve into descending spikes and rising bubbles, accompanied by strong gradients and increasingly complex vortical structures. This makes RT instability a stringent benchmark for assessing whether the proposed framework can concentrate high-order kinetic resolution in dynamically active regions while retaining lower-order descriptions elsewhere.
	The computational domain is $0\leq x\leq L_x$ and $0\leq y\leq L_y$, where $L_x=N_x\Delta x=0.256$ and $L_y=N_y\Delta y=1.024$. A constant external acceleration $\boldsymbol{a}=(0,-g)$ is imposed, with $g=2$. The initial state satisfies the hydrostatic condition. The pressure is first initialized with respect to the unperturbed interface $y_0=L_y/2$ as 
	\begin{equation}
		p(y)=
		\begin{cases}
			p_0\exp\left[\dfrac{g}{T_b}(y_0-y)\right],
			& y\leq y_0,\\[6pt]
			p_0\exp\left[-\dfrac{g}{T_u}(y-y_0)\right],
			& y>y_0,
		\end{cases}
	\end{equation}
	where $p_0=1.0$ is the reference pressure at the unperturbed interface. The upper and lower fluids are initialized with temperatures $T_u=1.0$ and $T_b=4.0$, respectively. The perturbed interface is prescribed as $y_c(x)=y_0+A_0\cos(2\pi x/{L_x})$, where the perturbation amplitude is $A_0=0.02N_x\Delta y=5.12\times10^{-3}$. Thus, one perturbation period is imposed in the horizontal direction. A smooth transition layer is introduced through
	\begin{equation}
		T(x,y)=\frac{T_b+T_u}{2}
		-\frac{T_b-T_u}{2}
		\tanh\left[\frac{y-y_c(x)}{W}\right],
	\end{equation}
	where $W=0.02N_x\Delta y$ is the transition-layer width. The initial density is calculated from $\rho(x,y)=p(y)/T(x,y)$. The computational grid contains $N_x\times N_y=256\times1024$ points, with $\Delta x=\Delta y=1.0\times10^{-3}$, $\Delta t=2.0\times10^{-5}$, and $S_i=2\times10^4$. Adiabatic no-slip boundary conditions are imposed at the top and bottom boundaries, while periodic boundary conditions are used in the horizontal direction.
	
	The spatial coupling in the RT instability simulation follows the $\mathrm{Kn}$-based model-selection criterion defined in Eq.~(\ref{eq:model_selection}). At each grid cell, the D2V9 model is selected when $\mathrm{Kn}<0.001$, the D2V16 model is used for $0.001\leq\mathrm{Kn}<0.01$, and the D2V25 model is activated when $\mathrm{Kn}\geq0.01$. As the instability evolves, interfacial deformation and local gradients modify the distribution of $\mathrm{Kn}$, allowing the active model to adapt dynamically in both space and time. The high-order D2V25 model is consequently concentrated near dynamically active regions, such as the spike tip, bubble head, and rolled-up interface, while lower-order models are retained in smoother regions.
	
	\begin{figure}
		\begin{center}
			\includegraphics[width=0.99\textwidth]{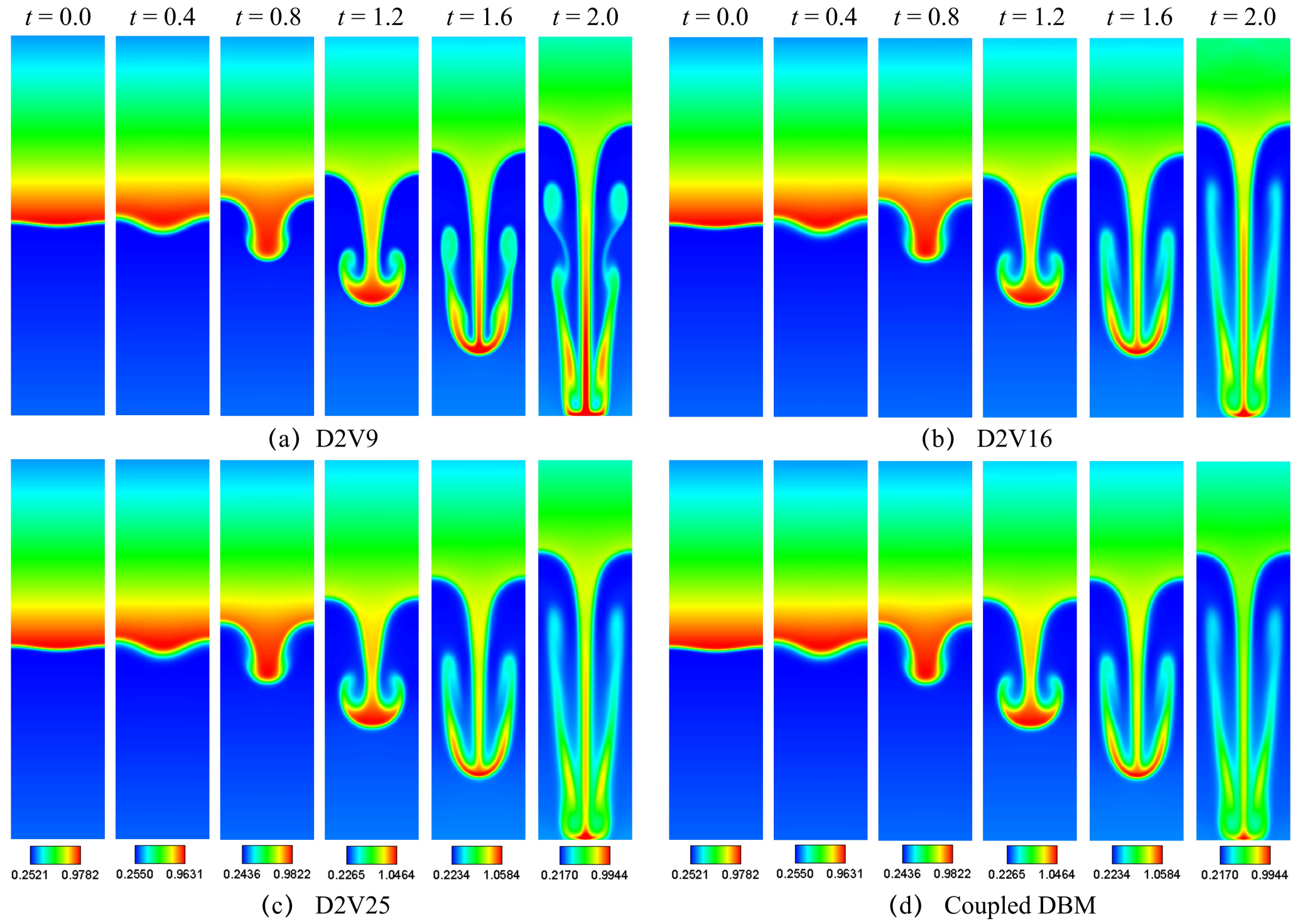}
		\end{center}
		\caption{Density fields of the RT instability at different times obtained using the individual D2V9, D2V16, and D2V25 models and the spatially coupled D2V9--D2V16--D2V25 model}
		\label{Fig16}
	\end{figure}
	
	Figure~\ref{Fig16} illustrates the density fields in the evolution of the RT instability. Panels (a)--(c) display the results obtained from the D2V9, D2V16, and D2V25, respectively. Panel (d) shows the results simulated by using the spatially coupled model. At the early stage, the four solutions exhibit nearly identical bubble--spike evolution. This indicates that the lower-order models are sufficient while the interface remains relatively smooth and the interfacial deformation is moderate. As the instability develops, differences become more apparent near the spike tip, the bubble sides, and the rolled-up interface, where the local gradients and non-equilibrium effects increase. 
	
	The individual D2V9 model reproduces the overall RT instability morphology but provides a less detailed description of the late-stage interfacial structures. The D2V16 model improves the representation of the interface and the associated deformation. The D2V25 model gives the most refined description of the dynamically active regions. The spatially coupled result agrees closely with the D2V25 result, particularly near the elongated spike, the bubble head, and the rolled-up interface. This agreement shows that the spatial coupling strategy preserves the essential RT instability dynamics while avoiding the uniform use of the most expensive velocity model.
	
	\begin{figure}
		\begin{center}
			\includegraphics[width=0.5\textwidth]{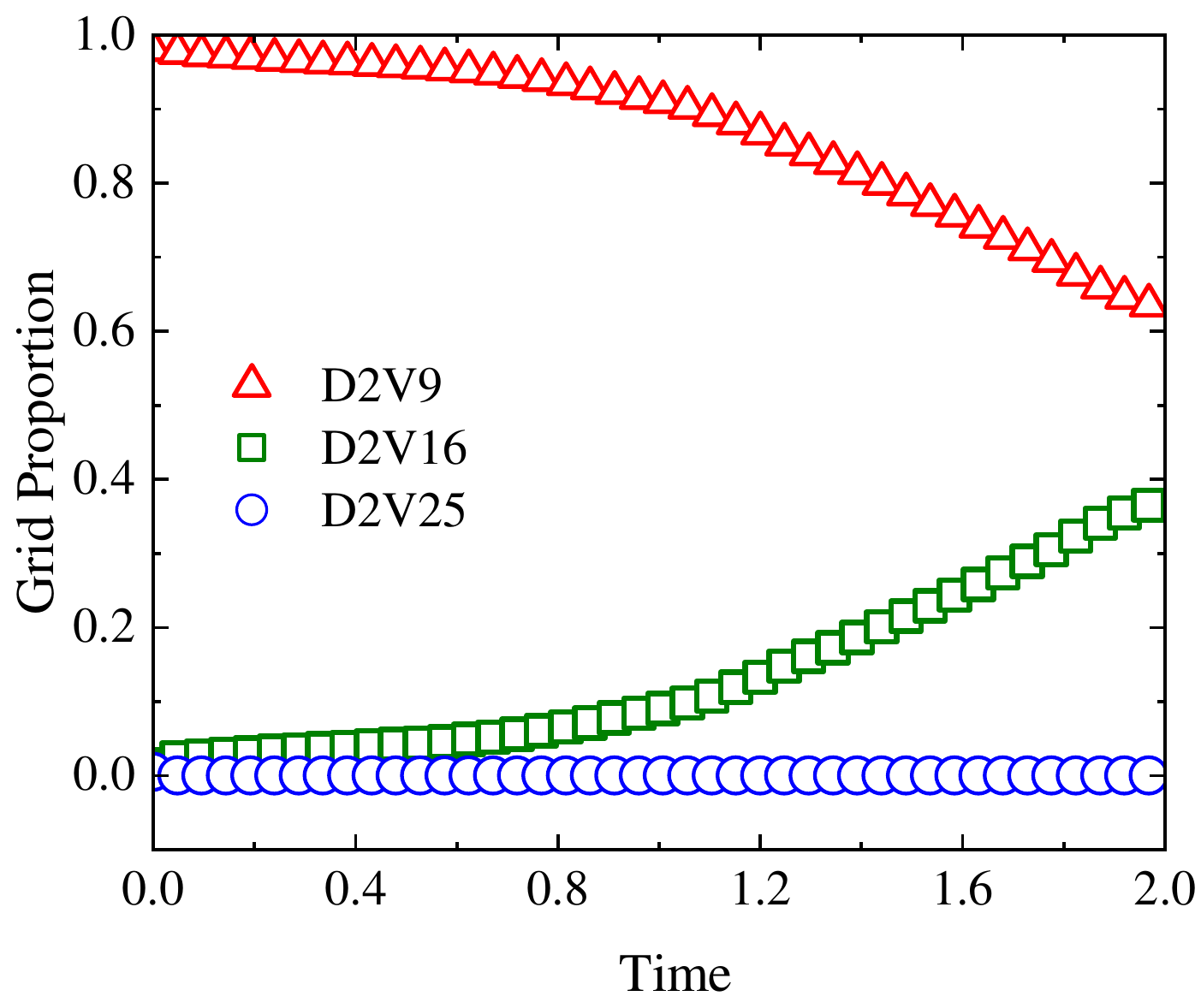}
		\end{center}
		\caption{Evolution of the numbers of grid cells assigned to the D2V9, D2V16, and D2V25 models during the spatially coupled RT instability simulation on a $256\times1024$ mesh}
		\label{Fig17}
	\end{figure}
	
	Figure~\ref{Fig17} shows the evolution of the numbers of grid cells assigned to the three velocity models. At the beginning of the simulation, most cells are assigned to D2V9 because the flow is close to equilibrium over most of the domain. As the instability develops, interfacial stretching and shear increase the local non-equilibrium intensity. Consequently, more cells are assigned to D2V16 to resolve the intermediate flow structures. The D2V25 model is activated only in a limited number of cells where the strongest gradients and non-equilibrium effects occur.
	
	The model allocation demonstrates that the coupled framework adapts the local kinetic resolution to the evolving flow field. High-order moments are retained in the regions that possess sharp physical gradients and significant TNE effects, whereas lower-order models are used in smoother regions with weak non-equilibrium effects. 
	
	The computational efficiency of the spatial coupling strategy is further evaluated under the same physical and numerical conditions, using a $256\times1024$ mesh and advancing the solution to $t=0.02$. The elapsed times of the uniform D2V25 model and the spatially coupled D2V9--D2V16--D2V25 model are $8116$ s and $3698$ s, respectively. Thus, the spatial coupling strategy reduces the computational cost by $54.44\%$, corresponding to a speedup factor of $2.19$. This improvement results from restricting the expensive D2V25 model to strongly non-equilibrium regions while advancing the remaining cells with the lower-cost models. 
	
	Taken together, the RT instability results therefore demonstrate that the proposed spatial coupling strategy can maintain the accuracy of the Burnett-level description while substantially improving computational efficiency in force-driven multiscale flows.
	
	\section{Conclusions}\label{IV}
	
	In this work, a new D2V25 discrete velocity model is constructed within the MRT-CDBM. It consists of one rest velocity, an inner circular shell of eight velocities with speed $v_a$, and an outer circular shell of sixteen velocities with speed $v_b$. The inner shell contains four axial and four diagonal directions. The outer shell contains four axial directions, four diagonal directions, and eight oblique directions generated by cyclic permutations of $(\pm\sqrt{3}/2,\pm1/2)$. The auxiliary internal-energy coordinate is assigned as $\eta_i=0$ for the rest velocity, $\eta_i=\eta_a$ for $i=2$--$5$ and $14$--$21$, $\eta_i=\eta_b$ for $i=6$--$9$ and $22$--$25$, and $\eta_i=\eta_c$ for $i=10$--$13$. The parameters $v_a$, $v_b$, $\eta_a$, $\eta_b$, and $\eta_c$ are adjustable. This velocity arrangement satisfies the required $25$ kinetic moment relations and improves the angular isotropy of the high-order central moments. Together with D2V25, the MRT-CDBM accurately describes compressible flows with tunable Prandtl number and specific-heat ratio, while providing direct access to TNE effects.
	
	Moreover, an adaptive multiscale coupling framework based on the MRT-CDBM is developed for compressible flows with external forcing. The framework unifies the Euler-, NS-, and Burnett-levels through the D2V9, D2V16, and D2V25 models, respectively. Model selection is performed adaptively in time and space according to the local $\mathrm{Kn}$. Specifically, the D2V9 model is selected for (near-)equilibrium regions (e.g., $\mathrm{Kn}<0.001$), the D2V16 model for moderately non-equilibrium regions (e.g., $0.001\leq\mathrm{Kn}<0.01$), and the D2V25 model for strongly non-equilibrium regions (e.g., $\mathrm{Kn}\geq0.01$). This allocation matches the kinetic resolution to the local flow state and avoids both insufficient resolution of localized non-equilibrium effects and unnecessary high-order computation. The key to the framework is the moment-based coupling strategy. Shared moments are transferred directly, whereas the additional high-order moments required by the target model are reconstructed from the local equilibrium state. The kinetic moments are then mapped to the target velocity space through the matrix-matching method. This procedure preserves the shared conserved and non-equilibrium information while improving the efficiency of multiscale model coupling.
	
	Finally, five benchmark problems are used to assess the different components of the framework. Couette flow verifies the adjustable Prandtl number and specific-heat ratio, the coupled momentum and thermal transport, and the associated non-equilibrium moments. The Sod shock tube confirms the ability of the new D2V25 model to resolve the rarefaction wave, contact discontinuity, and shock front. The free falling test illustrates the force formulation, mass conservation, and the analytical force-driven evolutions of momentum and total energy. The shock-wave propagation demonstrates the temporal coupling strategy. The D2V9, D2V16, and D2V25 models are activated successively as the shock develops, and the coupled results agree closely with the corresponding individual-model solutions. The RT instability problem evaluates the spatial coupling strategy in a strongly heterogeneous flow. The D2V25 model is assigned to dynamically active regions, while lower-order models are used elsewhere. This reduces the average computational cost and yields a speedup factor without compromising the essential interfacial and non-equilibrium dynamics. Overall, the proposed framework provides an accurate and efficient kinetic approach for force-driven compressible flows spanning the Euler-, NS-, and Burnett-levels.
	
	\section*{Acknowledgments}
	This work is supported by National Natural Science Foundation of China (under Grant Nos. U2242214, 12572341 and 12672381), Fujian Provincial Natural Science Foundation (under Grant No. 2026J001415), Humanities and Social Science Foundation of the Ministry of Education in China (under Grant No. 24YJCZH163), and the opening project of State Key Laboratory of Explosion Science and Safety Protection (Beijing Institute of Technology, under Grant No. KFJJ26-17M)
	
	\section*{CRediT authorship contribution statement}
	\textbf{Jianping Wang:} Writing -- original draft, Visualization, Validation, Methodology, Investigation, Data curation, Formal analysis. 
	\textbf{Huilin Lai:} Writing -- review \& editing, Supervision, Resources, Project administration, Funding acquisition.
	\textbf{Chuandong Lin:} Writing -- review \& editing, Methodology, Software, Conceptualization, Funding acquisition. 
	\textbf{Demei Li:} Writing -- review \& editing, Supervision, Resources, Project administration.

	\section*{Data availability} 
	The data supporting the findings of this study are available from the corresponding author upon reasonable request.
	
	\section*{Code availability} 
	The code used in this study is available from the corresponding author upon reasonable request.
	
	\section*{Competing interests}
	The authors declare that they have no relevant financial or non-financial interests to disclose.
	
	\appendix
	
	\section{Matrix expressions and moment relations}\label{APPENDIXA}
	
	The square transformation matrix $\textbf{C}$ in Eq.~(\ref{barfeq}) takes the form:
	\begin{equation}
		\mathbf{C}
		=
		\begin{pmatrix}
			C_{11} & C_{12} & \cdots & C_{1N} \\
			C_{21} & C_{22} & \cdots & C_{2N} \\
			\vdots & \vdots & \ddots & \vdots \\
			C_{N1} & C_{N2} & \cdots & C_{NN}
		\end{pmatrix},
		\label{Matrix_C_central}
	\end{equation}
	where the rows of $\mathbf{C}$ are grouped according to the discrete velocity set adopted. For the D2V9 model ($N=9$), only the first nine rows are used, namely
	$C_{1i}=1$, $C_{2i}=v_{ix}^*$, $C_{3i}=v_{iy}^*$, $C_{4i}=|\textbf{v}_i^*|^{2}+\eta_i^{2}$, $C_{5i}=v_{ix}^{*2}$, $C_{6i}=v_{ix}^{*}v_{iy}^{*}$, $C_{7i}=v_{iy}^{*2}$, $C_{8i}=(|\textbf{v}_i^*|^{2}+\eta_i^{2})v_{ix}^*$, and $C_{9i}=(|\textbf{v}_i^*|^{2}+\eta_i^{2})v_{iy}^*$.
	For the D2V16 model ($N=16$), seven further rows are appended up to the sixteenth component, namely
	$C_{10i}=v_{ix}^{*3}$, $C_{11i}=v_{ix}^{*2}v_{iy}^{*}$, $C_{12i}=v_{ix}^{*}v_{iy}^{*2}$, $C_{13i}=v_{iy}^{*3}$, $C_{14i}=(|\textbf{v}_i^*|^{2}+\eta_i^{2})v_{ix}^{*2}$, $C_{15i}=(|\textbf{v}_i^*|^{2}+\eta_i^{2})v_{ix}^{*}v_{iy}^{*}$, and $C_{16i}=(|\textbf{v}_i^*|^{2}+\eta_i^{2})v_{iy}^{*2}$.
	For the D2V25 model ($N=25$), nine more rows are appended up to the twenty-fifth component, namely
	$C_{17i}=v_{ix}^{*4}$, $C_{18i}=v_{ix}^{*3}v_{iy}^{*}$, $C_{19i}=v_{ix}^{*2}v_{iy}^{*2}$, $C_{20i}=v_{ix}^{*}v_{iy}^{*3}$, $C_{21i}=v_{iy}^{*4}$, $C_{22i}=(|\textbf{v}_i^*|^{2}+\eta_i^{2})v_{ix}^{*3}$, $C_{23i}=(|\textbf{v}_i^*|^{2}+\eta_i^{2})v_{ix}^{*2}v_{iy}^{*}$, $C_{24i}=(|\textbf{v}_i^*|^{2}+\eta_i^{2})v_{ix}^{*}v_{iy}^{*2}$, and $C_{25i}=(|\textbf{v}_i^*|^{2}+\eta_i^{2})v_{iy}^{*3}$.
	Here, $\mathbf{v}_i^{*}=\mathbf{v}_i-\mathbf{u}$ denotes the peculiar
	velocity relative to the local macroscopic velocity. The inverse
	transformation matrix $\mathbf{C}^{-1}$ is evaluated numerically and
	stored during initialization.
	
	The column matrix $\bar{\mathbf f}^{\mathrm{eq}}$ in Eq.~(\ref{barfeq}) takes the form:
	\begin{equation}
		\bar{\mathbf f}^{\mathrm{eq}}=\left( \bar{f}_1^\mathrm{eq}, \bar{f}_2^\mathrm{eq}, \cdots, \bar{f}_N^\mathrm{eq}\right)^\mathrm{{T}}
		\text{,}
	\end{equation}
	where the elements are grouped in the same manner. For the D2V9 model ($N=9$), the first nine elements are
	$\bar{f}^\mathrm{eq}_1=\rho$, $\bar{f}^\mathrm{eq}_2=0$, $\bar{f}^\mathrm{eq}_3=0$, $\bar{f}^\mathrm{eq}_4=\rho T\left(D+I\right)$, $\bar{f}^\mathrm{eq}_5=\rho T$, $\bar{f}^\mathrm{eq}_6=0$, $\bar{f}^\mathrm{eq}_7=\rho T$, $\bar{f}^\mathrm{eq}_8=0$, and $\bar{f}^\mathrm{eq}_9=0$.
	For the D2V16 model ($N=16$), seven further elements are appended up to the sixteenth component, namely
	$\bar{f}^\mathrm{eq}_{10}=0$ through $\bar{f}^\mathrm{eq}_{13}=0$, $\bar{f}^\mathrm{eq}_{14}=\rho T^2 \left(D+I+2\right)$, $\bar{f}^\mathrm{eq}_{15}=0$, and $\bar{f}^\mathrm{eq}_{16}=\rho T^2 \left(D+I+2\right)$.
	For the D2V25 model ($N=25$), nine more elements are appended up to the twenty-fifth component, namely
	$\bar{f}^\mathrm{eq}_{17}=3\rho T^2$, $\bar{f}^\mathrm{eq}_{18}=0$, $\bar{f}^\mathrm{eq}_{19}=\rho T^2$, $\bar{f}^\mathrm{eq}_{20}=0$, $\bar{f}^\mathrm{eq}_{21}=3\rho T^2$, $\bar{f}^\mathrm{eq}_{22}=0$, $\bar{f}^\mathrm{eq}_{23}=0$, $\bar{f}^\mathrm{eq}_{24}=0$, and $\bar{f}^\mathrm{eq}_{25}=0$.
	
	Additionally, the square matrix $\textbf{L}$ mapping raw kinetic moments to central moments is structured as a block-triangular polynomial shift-of-origin transformation whose non-zero entries are polynomials in the velocity components $u_x$, $u_y$. The explicit form follows the constructive pattern established by Wu \textit{et al}.~\cite{wu2025burnett}
	
\bibliographystyle{elsarticle-num}
\bibliography{References}
	
\end{document}